%% file: socg_intervalreduction.tex
\documentclass[a4paper,UKenglish,cleveref,autoref]{lipics-v2021}

\pdfoutput=1
\hideLIPIcs
\nolinenumbers

\title{Shared Matrix Reduction for Filtration Families}
\titlerunning{}

\author{Michael Kerber}{Institute of Geometry, Graz University of Technology, Austria}{kerber@tugraz.at}{https://orcid.org/0000-0002-8030-9299}{}
\author{Paul Leon Itzlinger}{Institute of Geometry, Graz University of Technology, Austria}{paul.itzlinger@tugraz.at}{https://orcid.org/0009-0008-4673-4233}{}
\Copyright{Kerber, Itzlinger}

\authorrunning{Kerber and Itzlinger}


\EventEditors{John Q. Open and Joan R. Access}
\EventNoEds{2}
\EventLongTitle{42nd Conference on Very Important Topics (CVIT 2016)}
\EventShortTitle{}
\EventAcronym{CVIT}
\EventYear{2016}
\EventDate{December 24--27, 2016}
\EventLocation{Little Whinging, United Kingdom}
\EventLogo{}
\SeriesVolume{42}
\ArticleNo{23}

\usepackage{mathtools}
\usepackage{xcolor}
\usepackage{tikz}
\usetikzlibrary{arrows.meta,calc}
\usepackage{placeins}
\usepackage[ruled,vlined,linesnumbered]{algorithm2e}

\makeatletter
\renewenvironment{algocf@Here}{\par\addvspace{\intextsep}\noindent%
  \def\@captype{algocf}%
  \begin{minipage}{\hsize}%
}{%
  \end{minipage}\par\addvspace{\intextsep}%
}
\makeatother

\AddToHook{cmd/appendix/before}{\crefalias{section}{appendix}}

\newcommand{\R}{\mathbb{R}}
\newcommand{\Sph}{\mathbb{S}}
\newcommand{\Ztwo}{\mathbb{Z}/2\mathbb{Z}}
\newcommand{\F}{\mathcal{F}}
\newcommand{\Q}{\mathcal{Q}}
\newcommand{\low}{\mathit{low}}
\newcommand{\cost}{\mathit{cost}}
\newcommand{\tbreak}{<_{\bowtie}}
\newcommand{\fmax}{f_{\mathrm{max}}}
\newcommand{\fmin}{f_{\mathrm{min}}}
\newcommand{\ellmax}{\ell_{\mathrm{max}}}
\newcommand{\ellmin}{\ell_{\mathrm{min}}}
\DeclarePairedDelimiterX{\ip}[2]{\langle}{\rangle}{#1, #2}

\begin{document}

\maketitle

\begin{abstract}
  Several modern concepts in topological data analysis 
  consider continuous families of $1$-parameter filtrations. Approximating
  such structures usually requires the computation of many persistent barcodes
  which are combinatorially similar to each other. In such cases, it is
  beneficial to preprocess the boundary matrix to avoid repeating the
  same matrix operations per barcode. Our work provides the theoretical
  foundations for this idea, defining matrix reduction for partial orders.
  Applying our framework to computing the persistent homology
  transform in $\R^2$ and $1$-parameter restrictions
  in multi-parameter persistence,
  we show experimentally that 
  the cost of preprocessing the matrix is quickly amortized by the more
  efficient barcode computation, even for a small number
  of samples.
\end{abstract}

\section{Introduction}
The paradigm of \emph{persistent homology} is to investigate the topological
properties of a data set across various scales and track the topological
changes~\cite{edels_harer_textbook,topology-and-data,oudot-textbook}.
For that, it is common to construct a sequence of nested simplicial complexes,
called a \emph{filtration}, and compute its \emph{(persistent) barcode},
a complete discrete invariant that captures its topological behavior
across scales. One reason for its success, proved by hundreds of
applications~\cite{donut}, is the existence of efficient algorithms
for barcode computation~\cite{twist,clear_and_compress,ripser,keeping_it_sparse,eirene,cohomology,roadmap}. These algorithms are based on \emph{matrix reduction}
which is Gaussian elimination of the boundary matrix of the simplicial
complex, where the order of rows and columns captures the filtration.

\begin{figure}[tb]
  \centering
  \resizebox{\textwidth}{!}{\input{slice_fig/slice_figure.tikz}}
  \caption{Illustration of $1$-parameter restrictions in $2$-parameter
    persistence in the context of the matching distance. Left: The simplicial
    complex is annotated with two grades. Middle: Every simplex corresponds
    to a point in the space of grades, and the restriction to a fixed
    line corresponds to ``pushing'' the point upwards or rightwards
    to the line. Right: The induced order of simplices yields a $1$-parameter
    filtration of simplicial complexes. This construction is valid for every
    (non-vertical) line of positive slope; two examples are displayed.}
  \label{fig:matching_illu}
\end{figure}
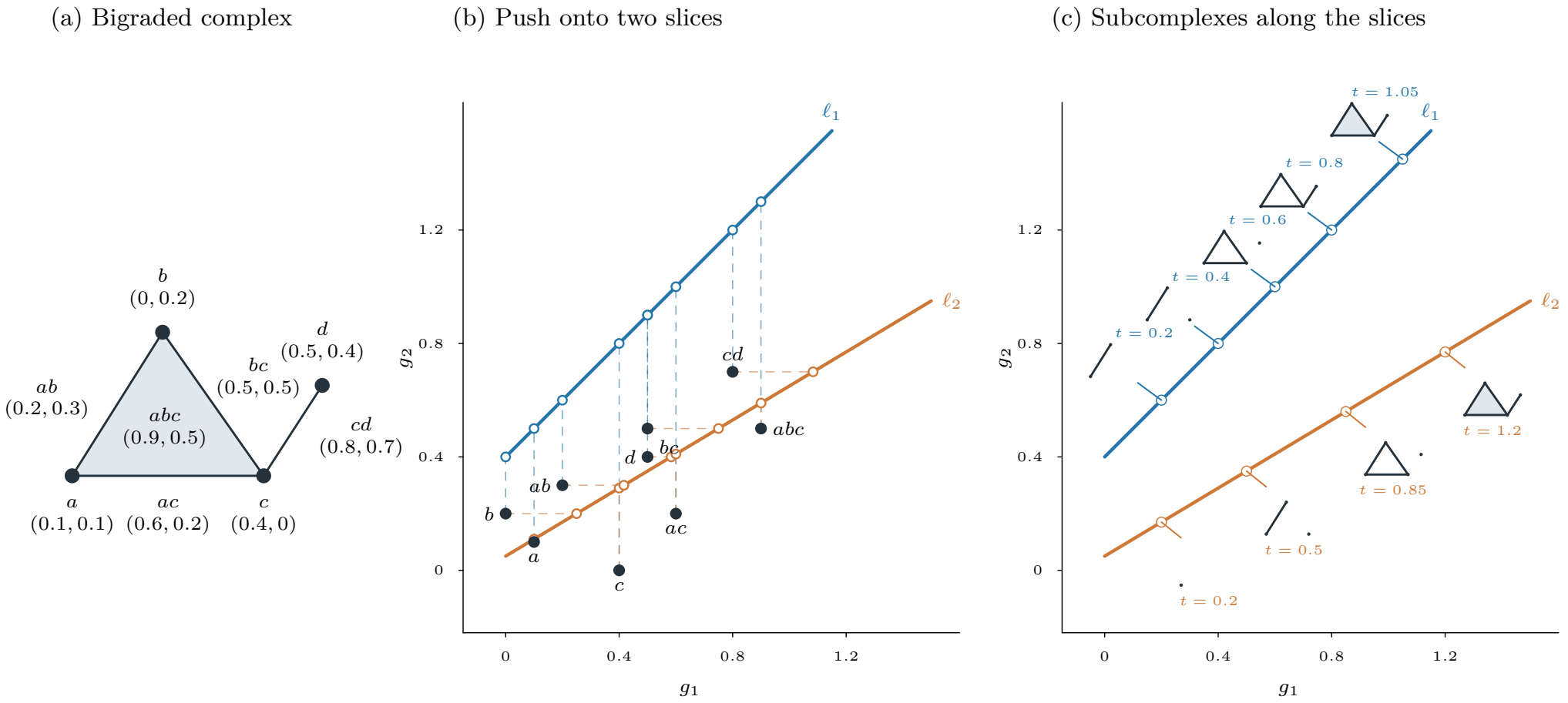

Contemporary extensions of this paradigm consider not only a single filtration
but a family of such filtrations instead. We discuss two examples in this work:
firstly, the \emph{persistent homology transform} (PHT)~\cite{turner_transform}
is the ensemble of barcodes over the height function of an embedded shape
in all directions parameterized by the unit circle (Figure~\ref{fig:pht_illu}).
It is known that this ensemble
of barcodes yields an exact geometric reconstruction of the underlying shape,
making the PHT an interesting object of recent research~\cite{ghrist_transform,curry_directions,turner_extended_transform}.
Secondly, the \emph{matching distance} of $2$-parameter persistence~\cite{italian-matching-first-reference,cerri_matching_stability} compares two $2$-parameter persistence modules
through comparing them among all $1$-parameter restrictions, parameterized
by all lines with positive slope (Figure~\ref{fig:matching_illu}).
The matching distance is computable in polynomial time, exactly~\cite{klo_matching_exact,bk-matching} and approximately~\cite{biasotti_matching,kn-matching},
making it an attractive option to compare $2$-parameter persistence modules
in practice.

\begin{figure}[tb]
  \centering
  \resizebox{\textwidth}{!}{\input{pht_fig/pht_figure.tikz}}
  \caption{Illustration of the persistent homology transform. A
    simplicial complex filtered in three height directions,
  together with the corresponding barcodes in homology dimensions $0$ and $1$.}
  \label{fig:pht_illu}
\end{figure}
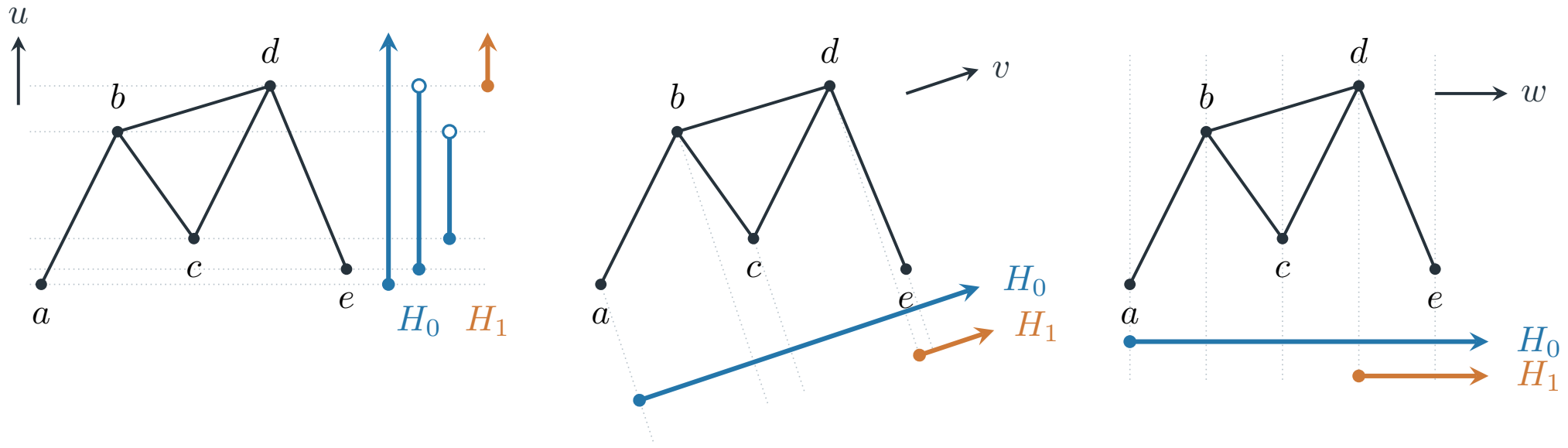

In both applications, approximating the respective structure requires
computing barcodes in several sampling directions, and the number of
such samples grows with the approximation quality. At the same time,
samples that are close-by in the parameter space tend to share
combinatorial structure, meaning that the corresponding barcode computations
perform almost the same matrix operations. To speed up the computation,
it is therefore natural to ask how this common structure can be exploited.

\subparagraph{Contributions}
We generalize both application scenarios into a common framework:
Given a complex $K$ and a (possibly infinite)
family $\F$ of real-valued functions
$f:K\to\R$ (e.g., height functions for the PHT), we explain
how to efficiently preprocess the pair $(K,\F)$ such that
the barcode for any $f\in\F$ can be computed fast.
The idea is to define a \emph{partial order} $\prec_\F$
in which a simplex $\sigma$ precedes a simplex $\tau$
if it does so in the filtration of \emph{every} $f\in\F$.
Then, we can partially reduce the boundary matrix of $K$ by column
operations that respect $\prec_\F$, effectively performing
column additions once in the preprocessing that would otherwise be
done for every single query. Moreover, we generalize the successful
reduction concepts of \emph{clearing}~\cite{twist, clear_and_compress}
and \emph{apparent pairs}~\cite{ripser}
to our partial order, leading to further speed-ups.

We show that our approach is successful in practice: our experimental
prototype shows that the initial cost of preprocessing the matrix
quickly pays off. Concretely, we observe in our experiments that typically, 
the initial cost of preprocessing is amortized after 40--60 barcode computations 
from $\F$, compared to the baseline without preprocessing.

The pay-off for our approach depends on the choice of the family $\F$.
We discuss this for PHTs: choosing $\F$ as the set of all directions
would yield a partial order $\prec_\F$  with no relations for simplices in the same dimension
and thus no performance gain. Therefore,
we split the space of directions into $t$ sectors with angle $\frac{2\pi}{t}$
each and consider one family per sector. In general, there is a trade-off:
choosing smaller families will allow more preprocessing and faster queries,
but requires keeping more preprocessed boundary matrices in memory.

Getting a ``rich'' partial order $\prec_\F$ also needs care about a technical
aspect that is usually not receiving much attention: A real-valued
$f:K\to\R$ might map two simplices to the same real value, but
the barcode computation requires a total order. That is commonly resolved
by ``breaking ties arbitrarily'' (respecting face-coface relations),
as any such refinement yields the same barcode.
Perhaps surprisingly, choosing an arbitrary tiebreaker for the family $\F$
can lead to a sparser partial order $\prec_\F$ than what is possible.
A substantial ingredient of our framework is
therefore how a ``good'' tiebreaker can be constructed efficiently.

\subparagraph{Related work}
There are several works that also avoid
computing persistence for related filtrations from scratch.
A notable example is \emph{persistence vineyards}~\cite{vineyards}
in which the barcode is updated whenever two simplices swap their filtration
order. For the exact computation of matching distances~\cite{bk-matching}
as well as for comparison of PHTs~\cite{kw-pht}, vineyards have been used
for an asymptotically fast algorithm. However, in practice, the number
of vineyard updates required to traverse an entire family of barcodes
tends to be prohibitively large for preprocessing.
Lesnick and Wright~\cite{lesnick2025fast,rivet} propose an efficient algorithm
to pre-compute all combinatorial types of barcodes for a $2$-parameter filtration using vineyards and other tools. Their data structure
critically depends on the number of bigrades which makes their approach
suitable if the input is sufficiently discretized.
Other works have suggested precomputing some ``warm-starts'',
that is, reductions of certain filtrations of a family, and doing
vineyard-type updates to move from a warm-start to a target barcode~\cite{luo_nelson_warm_starts,piekenbrock_perea_move_schedules}. While related in spirit,
our approach rather defines ``warm-starts'' as partially
reduced boundary matrices.

Another idea is to compress the simplicial input complex to an
algebraic representation of smaller description size:
\emph{minimal presentations} are a standard tool in multi-parameter persistence
that yields a generally much smaller representation of the complex
in terms of algebraic generators and relations without changing the
barcode in any direction. Efficient algorithms for computing these presentations
exist for $2$-parameters~\cite{fkr-compression,lw-minimal}. Our strategy
is orthogonal and can be combined with minimal presentations, as
matrix reductions are still required per query on the presentation matrices.

Harker, Mischaikow and Spendlove~\cite{hms-connection}
use discrete Morse theory to preprocess a
simplicial complex, with the goal to speed up subsequent barcode computations.
A major difference is that their definitions only allow matching and collapsing
Morse pairs with the same filtration value while our approach is able to process
simplices on different heights as long as they are related by $\prec_\F$.
Also, we employ the idea of compression via
Morse matchings implicitly, because our computed set of apparent pairs
can be interpreted as a Morse matching.

Finally, Chambers and Letscher~\cite{chambers-letscher} define the persistent
homology of a directed acyclic graph and give an algorithm to compute it.
While our partial order $\prec_\F$ yields such a DAG as well, our goal is different,
in that we use the partial order to speed up the barcode computation of its extensions.
We do not see how the persistence of the DAG itself would help us
with this task.

\subparagraph{Outline} We review the basics of barcode computation in Section~\ref{sec:basics}. We describe our general framework in Section~\ref{sec:family}
and its two application scenarios in Section~\ref{sec:applications}.
We report on the experiment outcomes in Section~\ref{sec:experiments}
and conclude in Section~\ref{sec:conclusion}.

\section{Basics of matrix reduction}\label{sec:basics}
We review the basic approach of how to compute the persistent barcode
of a real-valued function. All concepts introduced are
discussed in various textbooks and surveys
on topological data analysis~\cite{edels_harer_textbook,oudot-textbook,dey_wang_textbook,carlsson_mvj_textbook,ghrist_survey,edelsbrunner_morozonv_survey}.
We assume familiarity with
basic terminology of simplicial complexes and
with (simplicial) homology.
We only consider homology over $\Ztwo$, although our techniques
generalize to any finite field with minor adaptions.

\subparagraph{Barcodes of functions}
Throughout, $K$ is a finite simplicial complex with $n$ simplices.
A function $f: K \to \R$ is called \emph{face-monotone} if $f(\sigma) \leq f(\tau)$ whenever $\sigma$ is a face of $\tau$.
By monotonicity, every sublevel set $f^{-1}(-\infty,r]$ is a subcomplex
$K_r$ of $K$. They are nested, meaning that for $r\leq s$,
we have $K_r\subseteq K_s$.
Taking homology for fixed dimension $p\geq 0$ yields then
vector spaces $H_p(K_r)$ for every $r\in\R$, and linear maps
$H_p(K_r)\to H_p(K_s)$ whenever $r\leq s$. This data is called
the \emph{persistence module} of $f$.

The construction above yields a so-called \emph{tame} persistence module:
the homology can only change at finitely many grades, namely the values
in the image $f(K)$.
Therefore, the persistence module
can be described uniquely, up to isomorphism, as a finite collection of bars
of the form $[b_i,d_i)$ where $b_i$ is in $f(K)$,
and $d_i$ is in $f(K)\cup \{\infty\}$.
A bar corresponds to a $p$-dimensional homological feature
that comes into existence at scale $b_i$
and persists as non-trivial homology class until scale $d_i$ (or forever,
if $d_i=\infty$). The multiset of these bars is
called the \emph{(persistent) barcode} of $f$ in dimension $p$.
There is such a barcode in every dimension $p$ and
we call their disjoint union
the \emph{$f$-barcode} of $K$.

\subparagraph{Matrix reduction}
To compute the $f$-barcode, we build the boundary matrix $\partial$ of $K$
where the $i$-th row and the $i$-th column represent a simplex $\sigma_i$
of $K$, and the non-zero entries in column $i$ encode the boundary
of $\sigma_i$.
The simplices are sorted to respect $f$, that is, $f(\sigma_1)\leq f(\sigma_2)\leq\ldots\leq f(\sigma_n)$, and to respect face relations,
that is, whenever $\sigma_i$ is a face of $\sigma_j$ then $i\leq j$.

For an $(n\times n)$-matrix $M$ with columns $M_1,\ldots,M_n$,
we call a column operation of the form
$M_j\gets M_j+M_i$ with $i<j$ a \emph{left-to-right column addition}.
The \emph{pivot} of a non-zero column $M_j$, $\low(M_j)$,
is the maximal row index in which
$M_j$ has a non-zero entry. Clearly, if a left-to-right column addition
adds two columns with the same pivot, they cancel out and
the pivot of the updated
$M_j$ is smaller than before, or $M_j$ becomes trivial.
$M$ is called \emph{reduced} if no two non-zero columns of $M$ have
the same pivot.

The \emph{standard reduction algorithm} (Algorithm~\ref{alg:std-red})
performs left-to-right column additions
of columns with the same pivot until $M$ is reduced.
When applied on $M\gets\partial$ 
from above, the $f$-barcode can be read off
the reduced matrix $M$: let $d_1,\ldots,d_m$ denote the indices
of non-zero columns of $M$ and let $b_i$ denote the row index of the pivot
of column $d_i$. Furthermore, let $e_1,\ldots,e_\ell$ denote the
indices that do not appear among the $b_i$'s nor the $d_i$'s. Then,
\[ [f(\sigma_{b_1}),f(\sigma_{d_1})),\ldots,[f(\sigma_{b_m}),f(\sigma_{d_m})),
    [f(\sigma_{e_1}),\infty),\ldots,[f(\sigma_{e_\ell}),\infty)\]
    is the $f$-barcode (where bars with $f(\sigma_{b_i})=f(\sigma_{d_i})$ are ignored).

Algorithm~\ref{alg:std-red} has a choice in how to select
the next column addition, and that choice affects the final reduced matrix.
However, as a consequence
of the pairing lemma~\cite[p.~154]{edels_harer_textbook}, the pairs
$(b_i,d_i)$, and hence the $f$-barcode,
are the same irrespective of that choice.

\begin{algorithm}[H]
  \caption{Standard reduction algorithm}\label{alg:std-red}
  \KwIn{a matrix $M$}
  \KwOut{a reduced matrix}
  \While{There exist two non-zero columns $M_i$, $M_j$ with $i<j$
    and $\low(M_i) = \low(M_j)$}{
      $M_j \gets M_j + M_i$\;
  }
\end{algorithm}

\subparagraph{Tiebreaker}
There is a further choice when constructing $\partial$:
we totally order the simplices to respect $f$ and face relations, but,
for instance,
simplices with the same dimension and function values
can be ordered arbitrarily.
Different choices lead to different reduced matrices, and even the
pivot pairs $(b_i,d_i)$ can change. However, these pairings differ
only in exchanging
indices of simplices with the same function value and so,
when passing to $[f(\sigma_{b_i}),f(\sigma_{d_i}))$, the bars are still the
same for any choice.

In what follows, we will consider several functions and it will be important
to define a consistent ordering: we define
a \emph{tiebreaker} as a total order $\tbreak$ on $K$
that puts faces before cofaces. Once a tiebreaker has been chosen, it induces a
unique total order $<_f$ on $K$ as
\begin{equation*}\label{eq:induced-refinement}
  \sigma <_f \tau \quad :\iff \quad f(\sigma) < f(\tau) \, \text{ or } \, \left( f(\sigma) = f(\tau) \text{ and } \sigma \tbreak \tau \right).
\end{equation*}
Indeed, $<_f$ respects function values and face relations and
can be used as the order of $\partial$.

\subparagraph{Clearing}
We discuss a simple practical speed-up technique for matrix reduction~\cite{twist,clear_and_compress}: Let $i$ denote the pivot index of some column
at any point during the execution of Algorithm~\ref{alg:std-red}
with input $\partial$.
Then, the observation is that column $M_i$ in the final reduced matrix
must be zero, and just setting $M_i\gets 0$ (called \emph{clearing} $M_i$)
will not change the
result of the algorithm but avoids all further column additions on $M_i$
needed to cancel out its entries. To make that technique effective, it
is required to reduce the matrix in decreasing dimension, because
reducing columns/simplices in dimension $k$ will lead to clearing of
columns/simplices in dimension $k-1$.

\subparagraph{Apparent pairs}
A further improvement, for instance used in the Ripser library~\cite{ripser},
is based on the following observation:
If in $\partial$, a column $\partial_j$ has pivot $i$, and no column
left of $\partial_j$ contains $i$ in its boundary, then $i$ will still
be the pivot of $M_j$ in the reduced matrix $M$. In other words,
no column addition will ever be performed on $M_j$ during Algorithm~\ref{alg:std-red}. In this case, the pair $(\sigma_i,\sigma_j)$ is called an
\emph{apparent pair} in $\partial$.

\section{Reduction over a family}\label{sec:family}
\subparagraph{Problem statement}
Fixing a simplicial complex $K$ with boundary matrix $\partial$,
let $\tbreak$ be a tiebreaker
on the simplices of $K$. Then, for any face-monotone $f$,
the total order $<_f$ is uniquely defined.
Let $\cost(\partial, f)$ be the cost of computing the $f$-barcode, consisting of
\begin{itemize}
  \item re-ordering rows and columns of $\partial$ with respect to $<_f$, and
  \item performing \cref{alg:std-red} or an optimized version thereof.
\end{itemize}
Let $\F$ be a family of face-monotone functions. We assume
that the $f$-barcode is required for a finite set $\Q \subset \F$ of \emph{queries} (not known in advance). Naively, the total cost sums up to
\begin{equation*}\label{eq:naive-cost}
  \sum_{f \in \Q} \cost(\partial, f).
\end{equation*}
Our goal is to split this computation into a preprocessing step, which depends on $K$ and $\F$ but not on $\Q$, and a query step for each $f \in \Q$ so that the total cost sums up to
\begin{equation*}\label{eq:cost}
  \cost(\text{preprocessing}) + \sum_{f \in \Q} \cost(\text{query}(f)).
\end{equation*}
If $\cost(\text{query}(f))$ is significantly smaller than $\cost(\partial, f)$ then $\cost(\text{preprocessing})$ is amortized after a few queries and the approach pays off.

\subparagraph{Basic strategy}
Our central definition is the partial order $\prec_\F$ on $K$
defined via
\begin{equation*}
  \sigma \prec_\F \tau \quad :\iff \quad \sigma <_f \tau \text{ for all } f \in \F.
\end{equation*}
The idea is this: If $\sigma \prec_\F \tau$, and $\partial_\sigma$, $\partial_\tau$ are columns of the boundary matrix of $K$ (no matter how sorted), then $\partial_\sigma$ will precede $\partial_\tau$ in every order $<_f$ with $f\in\F$.
Therefore, the column addition $\partial_\tau\gets\partial_\tau+\partial_\sigma$
is possible in the preprocessing phase.

\subparagraph{Perfect tiebreakers}
In order to perform many preprocessing steps of the above kind, we need
$\prec_\F$ to be as ``rich'' as possible. However, recall that every
$<_f$, and thus also $\prec_\F$, depends on the tiebreaker $\tbreak$.
We demonstrate in the following simple example that the choice
of $\tbreak$ indeed influences the richness of $\prec_\F$:

Let $K$ consist of three simplices $a,b,c$ and
choose $\tbreak$ so that $a\tbreak b\tbreak c$.
Let $\F:=\{f_1,f_2\}$ so that $f_1(a)=f_1(c)<f_1(b)$ and $f_2(b)=f_2(c)<f_2(a)$.
Using $\tbreak$, we obtain the orders $a<_{f_1} c <_{f_1} b$ and 
$b <_{f_2} c <_{f_2} a$, and $\prec_\F$ is empty.
If we pick $c\tbreak b\tbreak a$ instead,
we get $c<_{f_1} a <_{f_1} b$ and $c <_{f_2} b <_{f_2} a$
and consequently, $c\prec_\F b$ and $c\prec_\F a$.

In the example, the second tiebreaker works better because it fits better
to the family $\F$. We make this precise in the following definition.

\begin{definition}\label{def:perf-tbreak}
  A tiebreaker $\tbreak$ is \emph{perfect} for $\F$ if for every
  two simplices $\sigma$, $\tau$ such that $f(\sigma)\leq f(\tau)$
  for all $f\in\F$ with at least one strict inequality, we have that
  $\sigma \tbreak\tau$.
\end{definition}

A perfect tiebreaker exists because the condition on $\sigma$
and $\tau$ in the definition induces an irreflexive and transitive order,
hence it can be extended to a total order.
Informally, a perfect tiebreaker ensures that ties for every $f$ are broken
as consistently as possible with respect to all other functions in $\F$.
For instance, the second tiebreaker in the example above is perfect.
With a perfect $\tbreak$, the question if $\sigma\prec_\F\tau$
reduces to comparing function values:

\begin{lemma}\label{lem:part-order}
  If $\tbreak$ is perfect, $\sigma \prec_\F \tau$ if and only if $\sigma \tbreak \tau$ and $f(\sigma) \leq f(\tau)$ for all $f \in \F$.
\end{lemma}
\begin{proof}
  If $\sigma \tbreak \tau$ and $f(\sigma) \le f(\tau)$, then $\sigma <_f \tau$ by the definition of $<_f$. If this holds for every $f \in \F$ then $\sigma \prec_\F \tau$. Conversely, $\sigma \prec_\F \tau$ implies $f(\sigma) \le f(\tau)$ for all $f \in \F$. If $f(\sigma) = f(\tau)$ for at least one $f$, then $\sigma \tbreak \tau$ again by definition of $<_f$. Otherwise the inequality is strict for all $f \in \F$ in which case Definition~\ref{def:perf-tbreak}
  implies $\sigma \tbreak \tau$.
\end{proof}

\cref{def:perf-tbreak} yields a general method to construct a perfect tiebreaker $\tbreak$: Picking any function $f \in \F$ it is valid to set $\sigma \tbreak \tau$ whenever $f(\sigma) < f(\tau)$. Computing all values for $f$ and sorting accordingly leaves only simplices $\sigma, \tau$ such that $f(\sigma) = f(\tau)$. Some of these ties may be broken by computing the values at another function. After $m$ iterations, only those simplex pairs whose values tie for all $m$ functions remain. This method is practical if a small number of iterations is enough to define $\tbreak$ completely.

\subparagraph{Reduction of a family}
We assume that $\tbreak$ is a perfect tiebreaker for $\F$.
First, we order rows and columns of $\partial$ with respect to $\tbreak$.
We want to run a similar reduction scheme as Algorithm~\ref{alg:std-red}
but several complications arise:
\begin{itemize}
\item We only allow adding the column of $\sigma_i$ to the column of $\sigma_j$
  if $\sigma_i\prec_\F\sigma_j$. Because $\partial$ is sorted with respect
  to $\tbreak$, all such column additions are left-to-right, but
  some left-to-right column additions might still not respect $\prec_\F$
  and hence would be out-of-order for some $f\in\F$. Hence, before every
  column addition, the $\prec_\F$-relation must be checked.
\item Because of the above, the matrix $M$ might maintain several columns
  with the same pivot entries, when the corresponding simplices are
  incomparable with respect to $\prec_\F$. This makes it more costly
  to determine columns to be added in the reduction process.
\item The pivot of a column might be different for different $f\in\F$.
  The definition of the pivot as the lowest non-zero row index with
  respect to $\tbreak$ does not reflect that.
\end{itemize}

To address the last item, we define the \emph{pivot set} $\low_\F(c)$
of a column $c$
as the set of row indices whose simplices are $\prec_\F$-maximal.
Clearly, the pivot set is not empty, as it contains at least the pivot
of the column (in the previous sense). Also, for every $f\in\F$, the pivot
of the column with respect to $<_f$ is part of the pivot set.\footnote{However,
  not every element in the pivot set is necessarily the pivot for
  some $f\in\F$. We provide an example in Appendix~\ref{app:family}.}

This leads to the following algorithm:
For every column $c$, we just look for a previous column with the same pivot
set and such that the simplices represented by the columns are in $\prec_\F$
relation. In that case, we perform the left-to-right column addition
and re-compute the pivot set of $c$. See Algorithm~\ref{alg:gen-red-I}.

In order to find a suitable previous column with the same pivot set,
the algorithm maintains a list of column indices for every pivot set.
When processing $c$, we scan the list and test the $\prec_\F$-relation
for every element to determine a possible column addition.

\begin{algorithm}[H]
  \caption{$\F$-reduction}\label{alg:gen-red-I}
  \KwIn{the boundary matrix $\partial$ of $K$, sorted by $\tbreak$}
  \KwOut{a partially reduced matrix $M$ obtained from $\partial$}
  $M\gets\partial$\;
  
  \While{there exist non-zero $M_i$, $M_j$, with $\low_\F(M_i) = \low_\F(M_j)$ and $\sigma_i \prec_\F \sigma_j$}{
      $M_j \leftarrow M_j + M_i$\;
  }
  
\end{algorithm}

\subparagraph{Reduction variants}
The condition $\low_\F(M_i) = \low_\F(M_j)$
in Algorithm~\ref{alg:gen-red-I} might be restrictive
if the pivot set has several elements.
We briefly mention two alternatives: instead of looking for
a single previous column, we can search
for a linear combination of previous columns that yields the same
pivot set (by solving a linear system) and add them to the currently reduced
column.
This leads to more reductions than Algorithm~\ref{alg:gen-red-I}
but makes the reduction more expensive.
Alternatively, we can only require that $\low_\F(M_i)$ and $\low_\F(M_j)$
share at least one element, and the former set is ``dominated''
by the latter set, meaning that every simplex $\sigma$
encoded in $\low_\F(M_i)$ satisfies $\sigma \prec_\F\tau$ for some
$\tau$ in $\low_\F(M_j)$. This also leads to more reductions, but it is no
longer guaranteed that the reduction reduces the pivot for every $f\in\F$.

We have experimentally tested both alternatives and did not observe a clear
advantage over testing $\low_\F(M_i) = \low_\F(M_j)$. Therefore,
we stick to the equality test for simplicity.

\subparagraph{$\F$-clearing and $\F$-apparent pairs}
During the execution of the above algorithm, if some column's pivot set
is a singleton set $\{i\}$, then $i$ is the pivot for the order $<_f$
for every $f\in\F$. The usual clearing trick implies
that the column of $\sigma_i$ is zero for every $f\in\F$, so
we can set that column to zero already in the preprocessing.
As for the original clearing, we proceed in decreasing dimensions
to make maximal use of this \emph{$\F$-clearing} optimization.

Furthermore, assume column $M_j$ has a singleton pivot set $\{i\}$,
and additionally for every further column $M_k$ that contains row index $i$,
we have $\sigma_j\prec_\F\sigma_k$. Then, it follows directly that
$(\sigma_i,\sigma_j)$ is an apparent pair for every $f\in\F$. We hence
call it an \emph{$\F$-apparent pair}.

Given an $\F$-apparent pair $(\sigma_i,\sigma_j)$, we can add column $M_j$
to every column $M_k$ that contains $i$ as row index. The effect is that the
$i$-th row is ``cleared out'' except for the entry in $M_j$, hence
$M_j$ will not be needed anymore for matrix reductions in any query.

We extend our preprocessing algorithm as follows:
Before starting the reduction process, the matrix is scanned for $\F$-apparent
pairs, and these pairs are stored in an array $A$. For every
$(\sigma_i,\sigma_j)$, we clear out row $i$ as above, and afterwards remove
row $i$ and column $M_j$ from the matrix.
Subsequently, Algorithm~\ref{alg:gen-red-I} is applied on the remaining matrix.
The pseudo-code is given in Algorithm~\ref{alg:gen-red-III} (Appendix~\ref{app:pseudo}). 

\subparagraph{Query reduction}
Let $M$ be the matrix obtained by the preprocessing. A query for $f\in\F$
is answered as follows: The rows and columns of $M$ are re-sorted
with respect to $<_f$, and the standard barcode algorithm 
(with clearing) is applied on $M$ to obtain the $f$-barcode.
Moreover, if the apparent pairs have been stored in the preprocessing,
the $f$-barcode is extended with bar $[f(\sigma_i),f(\sigma_j))$
for every $(\sigma_i,\sigma_j)\in A$.
We show pseudo-code for how to handle a query in Algorithm~\ref{alg:f-red}
(Appendix~\ref{app:pseudo}).

The practical benefit of the set $A$ is that re-sorting the matrix with
respect to $<_f$ is typically a time-consuming step in the query.
By removing the $\F$-apparent pairs, we reduce the cost of this step,
as the matrix is smaller (at least if the number of $\F$-apparent pairs
is large). We show the effect at the end of Section~\ref{sec:experiments}.

\section{Applications}\label{sec:applications}

There are two major computational predicates in Section~\ref{sec:family}
that are application-specific:
\begin{itemize}
\item We need to compute a perfect tiebreaker $\tbreak$ efficiently.
\item We need to determine efficiently whether $\sigma\prec_\F\tau$
  for two simplices. By Lemma~\ref{lem:part-order}, this reduces
  to determining whether $f(\sigma)\leq f(\tau)$ for every $f\in\F$.
\end{itemize}

In the following, we will explain how to realize these two predicates
for the two examples introduced in the introduction.

\subsection{Persistent homology transform}\label{sec:pht}

Let $K$ be a geometric simplicial complex, linearly embedded in $\R^2$. For a direction $\omega \in \Sph^1 \subset \R^2$, the \emph{height function in direction $\omega$} $h_\omega(p):=\ip{p}{\omega}$ extends to simplices $\sigma = (v_0, \dots, v_d)$ of $K$ by $h_\omega(\sigma) := \max_i h_\omega(v_i)$. Observe that every height function is face-monotone by construction and hence induces a barcode. The PHT maps each direction $\omega$ to the barcode of $h_\omega: K \to \R$. Comparing two PHTs~\cite{kw-pht} requires such barcodes across a large number of directions on the circle. Our theory may thus be used to speed this process up.

\begin{figure}[tb]
  \centering
  \begin{tikzpicture}[line cap=round, font=\footnotesize, >={Stealth[length=3.5pt]},
      env/.style={line width=1.3pt}, vc/.style={thin},
      chk/.style={circle, fill, inner sep=1.1pt}]
    \begin{scope}
      \coordinate (v1) at (2.2,0.4); \coordinate (v2) at (1.6,1.8);
      \coordinate (v0) at (0.2,2.0);
      \draw[thick] (v0) -- (v1) -- (v2) -- cycle;
      \node at (1.33,1.4) {$\tau$};
      \draw[->] ($(v1)!0.3!(v2)$) -- ++(23.2:0.55) node[right] {$\omega'$};
      \draw[->] ($(v2)!0.5!(v0)$) -- ++(81.9:0.55) node[above] {$\omega''$};
      \foreach \p/\l/\pos in {v0/v_0/left, v1/v_1/below, v2/v_2/above right}
        \node[chk, label={\pos:$\l$}] at (\p) {};
      \begin{scope}[shift={(0.0,0.1)}] %
        \draw[->] (0,0) -- (0:0.8) node[right] {$a$};
        \draw[->] (0,0) -- (120:0.8) node[left] {$b$};
        \draw (0:0.35) arc[start angle=0, end angle=120, radius=0.35];
        \node at (60:0.55) {$I$};
      \end{scope}
      \node at (1.2,-0.75) {(a)};
    \end{scope}
    \begin{scope}[xshift=4.0cm, x=0.025cm, y=1.6cm, shift={(0,-1.35)}]
      \begin{scope}
        \clip (0,1.35) rectangle (120,2.65);
        \draw[vc, domain=0:120, samples=60] plot (\x, {2.2*cos(\x)+0.4*sin(\x)});
        \draw[vc, domain=0:120, samples=60] plot (\x, {1.6*cos(\x)+1.8*sin(\x)});
        \draw[vc, domain=0:120, samples=60] plot (\x, {0.2*cos(\x)+2.0*sin(\x)});
        \draw[env, domain=0:23.2,    samples=20] plot (\x, {2.2*cos(\x)+0.4*sin(\x)});
        \draw[env, domain=23.2:81.9, samples=40] plot (\x, {1.6*cos(\x)+1.8*sin(\x)});
        \draw[env, domain=81.9:120,  samples=30] plot (\x, {0.2*cos(\x)+2.0*sin(\x)});
      \end{scope}
      \draw (0,1.35) -- (120,1.35);
      \draw[densely dotted] (23.2,1.35) -- (23.2,2.18);
      \draw[densely dotted] (81.9,1.35) -- (81.9,2.007);
      \foreach \t/\l in {0/a, 23.2/\omega', 81.9/\omega'', 120/b}
        \draw (\t,1.38) -- (\t,1.32) node[below] {$\l$};
      \node[right] at (120,1.632) {$h_\omega(\tau)$};
      \node at (60,0.88) {(b)};
    \end{scope}
  \end{tikzpicture}
  \caption{(a) A triangle $\tau$ and a short arc $I=[a,b]$. At $\omega' \in I$, the two vertices $v_1,v_2$ have equal height, similarly at $\omega''$ the vertices $v_2,v_0$ are tied. (b) The curves of the vertices of $\tau$.  Their upper envelope corresponds to $h_\omega(\tau)$, with kinks at $\omega'$ and $\omega''$.}
  \label{fig:pht-envelope}
\end{figure}
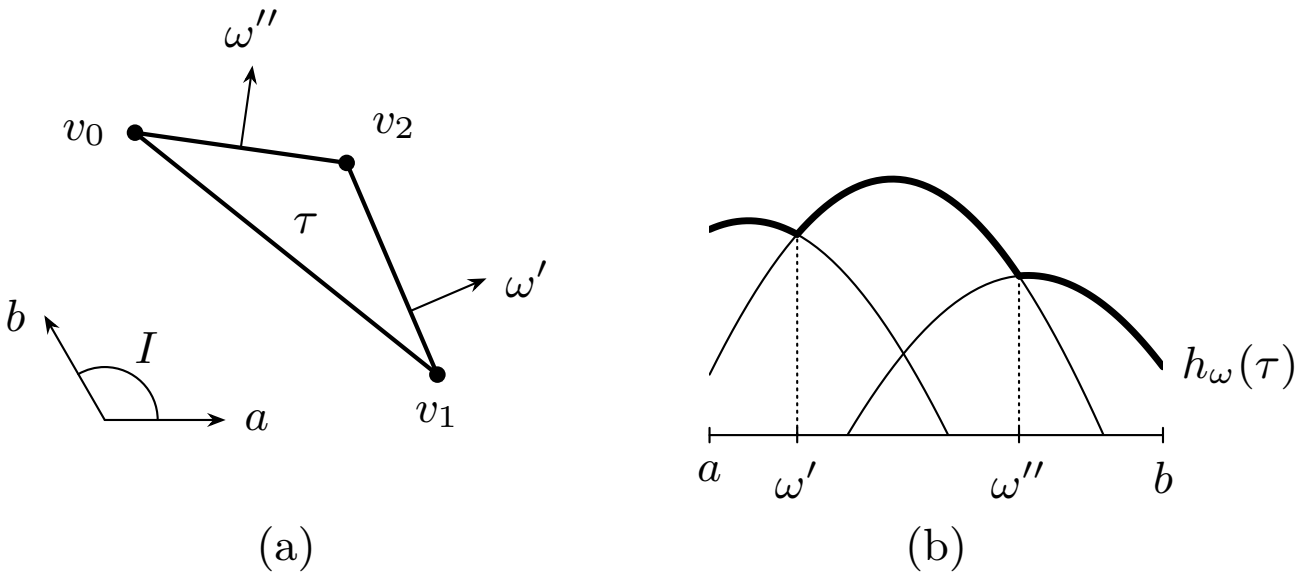

\subparagraph{Setup of the family}
We call an arc $I=[a,b]\subset\Sph^1$ \emph{short} if $\vert b-a \vert < \pi$. Over $I$, every vertex $v$ yields a sinusoidal curve $\omega\mapsto h_\omega(v)$. For a simplex $\sigma$, $\omega\mapsto h_\omega(\sigma)$ is the upper envelope of the curves of its vertices, cf.~\cref{fig:pht-envelope}.
Any short arc $I$ yields a family of face-monotone functions $\F_I:=\{h_\omega:\omega\in I\}$. We say that $\sigma$ lies \emph{(strictly) below} $\tau$ if $h_\omega(\sigma) \leq h_\omega(\tau)$ for all $\omega\in I$ (with at least one strict inequality). Over $I$, two curves induced by two vertices $v \neq w$ can only intersect once since $h_\omega(w)-h_\omega(v)=\ip{w-v}{\omega}$ vanishes only in the two directions orthogonal to $w-v$. So, $v$ lies below $w$ exactly when $h_a(v) \leq h_a(w)$ and $h_b(v) \leq h_b(w)$. The \emph{kinks} of an envelope $h_\omega(\sigma)$ are those directions where two vertices of $\sigma$ are both highest. At most two such directions occur in $I$ for any given simplex as illustrated in \cref{fig:pht-envelope}.

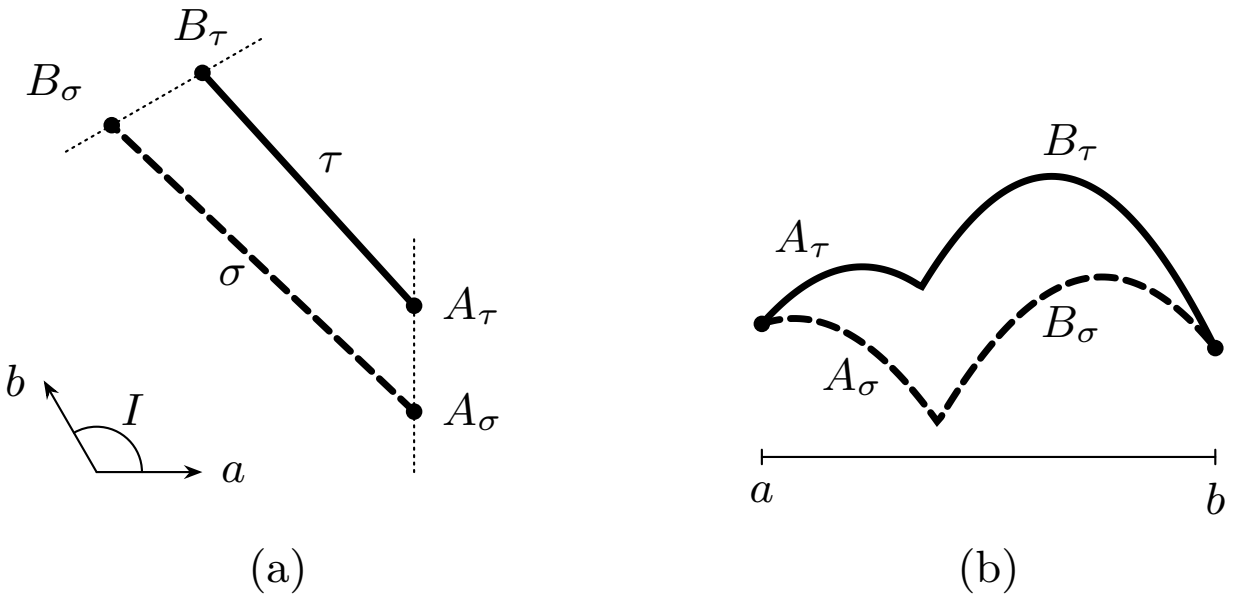
\begin{figure}[tb]
  \centering
  \begin{tikzpicture}[line cap=round, font=\footnotesize, >={Stealth[length=3.5pt]},
      env/.style={line width=1.3pt},
      envd/.style={line width=1.3pt, dash pattern=on 3.5pt off 2pt},
      sup/.style={densely dotted},
      chk/.style={circle, fill, inner sep=1.1pt}]
    \begin{scope}
      \coordinate (As) at (2,0.3);   \coordinate (At) at (2,1.0);
      \coordinate (Bs) at (0,2.194); \coordinate (Bt) at (0.6,2.54);
      \draw[sup] (2,-0.1) -- (2,1.45); %
      \draw[sup] ($(Bs)+(210:0.35)$) -- ($(Bt)+(30:0.45)$); %
      \draw[env]  (At) -- (Bt);
      \draw[envd] (As) -- (Bs);
      \node[chk, label={right:$A_\tau$}]   at (At) {};
      \node[chk, label={right:$A_\sigma$}] at (As) {};
      \node[chk, label={above left:$B_\sigma$}]  at (Bs) {};
      \node[chk, label={above:$B_\tau$}]   at (Bt) {};
      \node at (1.45,1.95) {$\tau$};
      \node at (0.8,1.2)   {$\sigma$};
      \begin{scope}[shift={(-0.1,-0.1)}] %
        \draw[->] (0,0) -- (0:0.7) node[right] {$a$};
        \draw[->] (0,0) -- (120:0.7) node[left] {$b$};
        \draw (0:0.3) arc[start angle=0, end angle=120, radius=0.3];
        \node at (60:0.48) {$I$};
      \end{scope}
      \node at (1.1,-0.75) {(a)};
    \end{scope}
    \begin{scope}[xshift=4.3cm, x=0.025cm, y=1.6cm, shift={(0,-1.45)}]
      \begin{scope}
        \clip (0,1.45) rectangle (120,2.8);
        \draw[env, domain=0:120, samples=120]
          plot (\x, {max(2*cos(\x)+1.0*sin(\x), 0.6*cos(\x)+2.54*sin(\x))});
        \draw[envd, domain=0:120, samples=120]
          plot (\x, {max(2*cos(\x)+0.3*sin(\x), 2.194*sin(\x))});
      \end{scope}
      \draw (0,1.45) -- (120,1.45);
      \foreach \t/\l in {0/a, 120/b}
        \draw (\t,1.48) -- (\t,1.42) node[below] {$\l$};
      \node[chk] at (0,2) {}; \node[chk] at (120,1.9) {};
      \node[above left]  at (24,2.2)  {$A_\tau$};
      \node[below]       at (24,1.93) {$A_\sigma$};
      \node[above]       at (82,2.6)  {$B_\tau$};
      \node[below]       at (82,2.15) {$B_\sigma$};
      \node at (60,0.98) {(b)};
    \end{scope}
  \end{tikzpicture}
  \caption{(a) A pair of edges $\sigma$ and $\tau$ with $h_a(\sigma)=h_a(\tau)$ and $h_b(\sigma)=h_b(\tau)$. (b) Their envelopes agree at $a$ and $b$, yet $\sigma$ lies strictly below $\tau$. Right after $a$, the envelopes follow the curves of $A_\sigma$ and $A_\tau$, and $\sigma$ is sorted first, since $h_b(A_\sigma) < h_b(A_\tau)$. Likewise right before $b$, the envelopes follow the curves of $B_\sigma$ and $B_\tau$.}
  \label{fig:pht-slopes}
\end{figure}

\subparagraph{Realizing the predicates}
To build a perfect tiebreaker $\tbreak$ we follow the method explained in \cref{sec:family}: We start by setting $\sigma \tbreak \tau$ whenever $h_a(\sigma) < h_a(\tau)$. If their heights agree at $a$ we set $\sigma \tbreak \tau$ whenever $h_b(\sigma) < h_b(\tau)$. We show that the remaining ties can be broken without much computational work. The basic idea is the following: A pair $(\sigma, \tau)$ whose heights tie at both endpoints can only be realized by a couple of configurations in $\R^2$. For example, if the vertex $A_\sigma$ of $\sigma$ that realizes the envelope of $\sigma$ around $a$ is truly different from the analogous vertex $A_\tau$ of $\tau$, the curves $h_\omega(A_\sigma), h_\omega(A_\tau)$ cannot intersect a second time inside $I$. If one defines $B_\sigma, B_\tau$ for the endpoint $b$ in the same way, the same observation holds for $h_\omega(B_\sigma), h_\omega(B_\tau)$. This is illustrated in \cref{fig:pht-slopes}.
Extending the lexicographic sort to $(h_a(\sigma), h_b(\sigma), h_b(A_\sigma), h_a(B_\sigma))$ guarantees that such pairs are also correctly sorted. The remaining possible configurations work similarly. They are discussed in \cref{app:pht}.

It remains to describe the test $\sigma \prec_{\F_I} \tau$. By \cref{lem:part-order} we only need to test if $\sigma$ lies below $\tau$ for those simplices where $\sigma \tbreak \tau$ holds. This is most simply achieved by iterating over the vertices $v$ of $\sigma$. As it is not necessarily the case that a single vertex $w$ of $\tau$ dominates throughout $I$, we need to look not only at the heights of $\tau$ at $a$ and $b$ but also at the (at most two) kinks $\mathcal{K}$ of the envelope of $\tau$. More precisely, $\sigma$ lies below $\tau$ exactly when $h_\omega(v) \leq h_\omega(\tau), \, \omega \in \{a, b\} \cup \mathcal{K}$ for all vertices $v$ of $\sigma$.

\subsection{Restrictions in $2$-parameter persistence}
Recall that a face-monotone function $f:K\to\R$ gives rise to
a simplicial filtration through the sublevel sets. Extending this
construction, consider two face-monotone functions $f_1,f_2:K\to\R$
and consider, for $(r,s)$, the intersection $K_{r,s}:=f_1^{-1}(-\infty,r]\cap f_2^{-1}(-\infty,s]$.
Defining the partial order $(a,b)\leq (c,d)$ if $a\leq c$ and $b\leq d$,
we get that if $(r,s)\leq(r',s')$, $K_{r,s}\subseteq K_{r',s'}$,
which is called a \emph{bifiltration} of $K$.

An alternative way to describe $K_{r,s}$ is to annotate every simplex $\sigma$
with its \emph{bigrade} $g(\sigma):=(f_1(\sigma),f_2(\sigma))$.
Then $K_{r,s}$ consists exactly of those simplices $\sigma\in K$ for which
$g(\sigma)\leq (r,s)$. Bifiltrations that can be expressed
in this form are called \emph{$1$-critical}.

While the bifiltration is determined solely by two face-monotone functions
$f_1$ and $f_2$, their interactions give rise to a $2$-dimensional array
of homology groups and linear maps (a $2$-parameter persistence module)
which is difficult to analyze. A common approach is to study its properties
under $1$-parameter restrictions: we fix a line $\ell$ in $\R^2$ with
positive slope, called a \emph{slice}. Let $\ell$ be parameterized
such that its \emph{origin}, $\ell(0)$, is the (unique) intersection of $\ell$ with the
positive $x$- or $y$-axis. Along $\ell$, the bifiltration on $K$
restricts to a standard filtration; every simplex $\sigma$ enters the filtration
on $\ell$ covertically above its bigrade (if $g(\sigma)$ is below $\ell$), or cohorizontally right of its bigrade (if $g(\sigma)$ is
above $\ell$)~-- see Figure~\ref{fig:matching_illu} (middle).
These projections (called \emph{pushes})
define a face-monotone function $f_\ell:K\to\R$.

The family of these functions, parameterized over all slices $\ell$ has
been studied in multi-parameter persistence, for instance, in the context
of visualization~\cite{rivet} and for the computation of the matching distance.

\subparagraph{Setup of the family}
For simplicity, we assume that all bigrades are in the upper-right quadrant
of $\R^2$ (which can always be achieved by a translation).
For concreteness, we restrict to a family $\F$ of slices
that intersect the $x$-axis in $[\mu_1,\mu_2]$
and have slope in $[\lambda_1,\lambda_2]$. 
To motivate this choice,
this family of slices becomes a rectangle in the dual space under a standard
point-line duality from geometry, and the approach by Kerber and Nigmetov~\cite{kn-matching} performs a quad-tree subdivision on such boxes, requiring
computing the barcodes along many slices within the box if the subdivision
subdivides to a high resolution. Hence, our preprocessing approach, if
efficiently performed,
has the potential to speed up such approximate matching distance calculations.
We omit the technical details of
this correspondence and work with the geometric setup in primal space for this
work.

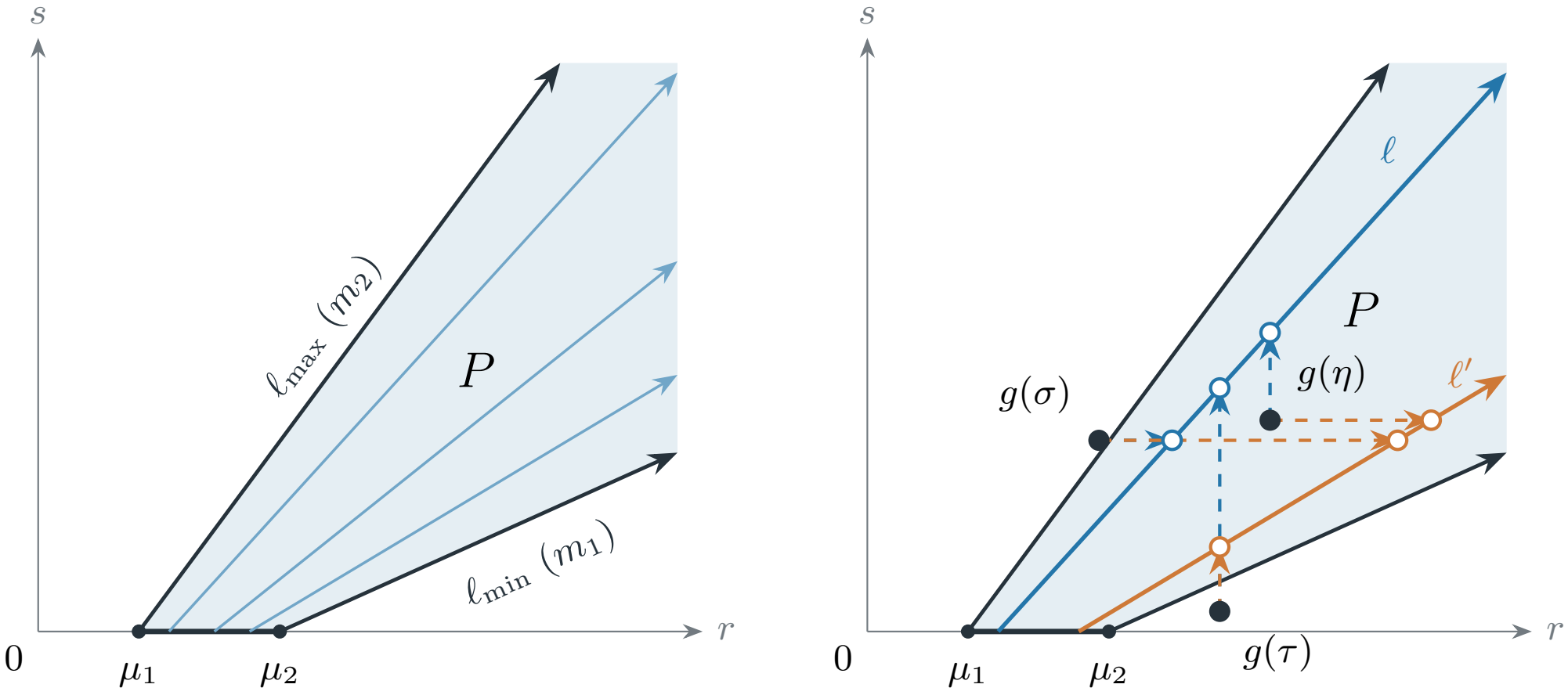
\begin{figure}[tb]
  \centering
  \resizebox{\textwidth}{!}{\input{p_polytope_fig/p_polytope.tikz}}
\caption{Illustration of the family of slices. Left: The two extremal
  slices $\ellmin$, $\ellmax$ and three further example slices. Right:
  The pushes of three bigrades on two sample slices.}
  \label{fig:polytope}
\end{figure}

In our setup, we distinguish the lines $\ellmax$ with origin at $\mu_1$
and slope $\lambda_2$, and $\ellmin$ with origin $\mu_2$ and slope $\lambda_1$.
Together with the $x$-axis between $\mu_1$ and $\mu_2$,
these lines define an unbounded convex polytope $P$. It is simple to see
that for every slice in the family, the positive part, and hence
all pushes of simplices, happen in $P$ (see Figure~\ref{fig:polytope}). We let $\fmax,\fmin$ denote the face-monotone functions
that correspond to $\ellmax,\ellmin$, respectively.

We show that the order along $\ellmax$ and $\ellmin$ determines
the order in the entire family:

\begin{lemma}\label{lem:restriction_property}
For two simplices $\sigma$, $\tau$, we have $f(\sigma)\leq f(\tau)$ for all
  $f\in\F$ if and only if $\fmax(\sigma)\leq\fmax(\tau)$ and $\fmin(\sigma)\leq\fmin(\tau)$.
\end{lemma}
\begin{proof}
We give a pictorial proof based on Figure~\ref{fig:restriction_proof}.
A more formal argument is exposed in Appendix~\ref{app:applications}.
We assume for the non-trivial direction that there is some $f_0\in\F$
for which $f_0(\sigma)>f_0(\tau)$, but $\fmax(\sigma)\leq\fmax(\tau)$
holds. Looking at Figure~\ref{fig:restriction_proof} (left), we observe
that the bigrade of $\sigma$ must lie somewhere on the curve $L_\sigma$,
and similarly for $\tau$. Consequently, the push of $\sigma$ to $\ellmax$ must
be somewhere in the interval $I_\sigma$, also depicted, and the same for $I_\tau$.
As $\fmax(\sigma)\leq\fmax(\tau)$, both must lie in $I_\sigma\cap I_\tau$.
Looking at Figure~\ref{fig:restriction_proof} (right), this implies that
the push of $\sigma$ to $\ellmin$ is determined, and is right
of the push of $\tau$ to $\ellmin$, no matter where the bigrade of $\tau$
is located.
\end{proof}

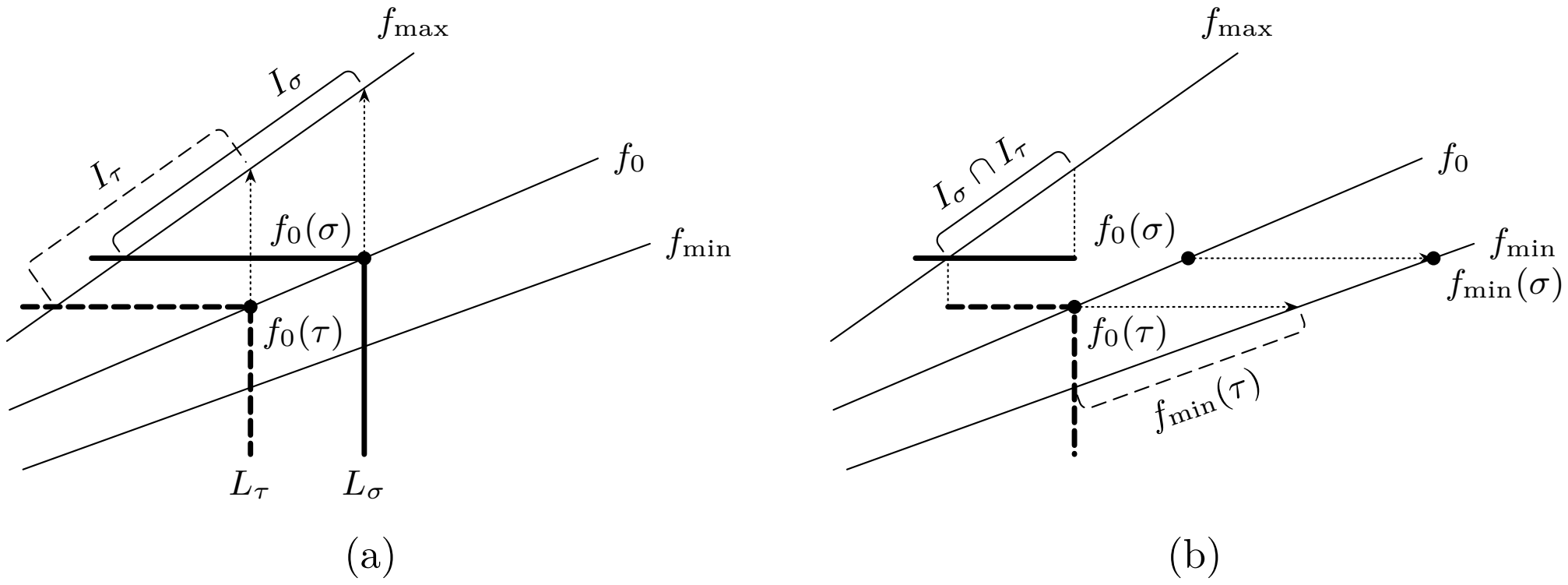
\begin{figure}[tb]
  \centering
  \tikzset{
    pushfig/.style={
      scale=0.46, line cap=round, font=\footnotesize,
      >={Stealth[length=3.5pt]},
      ptdot/.style={circle, fill, inner sep=1.2pt},
      dashpat/.style={dash pattern=on 3.5pt off 2pt},
      sig/.style={line width=1.3pt}, %
      tau/.style={line width=1.3pt, dashpat}, %
      push/.style={densely dotted, ->},
      guide/.style={densely dotted},
      bracket/.style={rounded corners=2pt},
      lbl/.style={anchor=north west, inner sep=1pt},
      lblsig/.style={anchor=south east, inner sep=1pt},
    },
  }%
  \newcommand*{\pushgeometry}{%
    \coordinate (Ma) at (4.4,6.77);  \coordinate (Mb) at (13.45,13.17); %
    \coordinate (Oa) at (4.9,5.82);  \coordinate (Ob) at (15.25,10.24); %
    \coordinate (Na) at (5.15,4.72); \coordinate (Nb) at (17.6,9.2); %
    \coordinate (n)  at (-0.578,0.817); %
    \coordinate (nn) at (0.339,-0.941); %
    \coordinate (fs) at ($(Oa)!0.633!(Ob)$); %
    \coordinate (ft) at ($(Oa)!0.43!(Ob)$); %
    \coordinate (fsL) at ($(fs)+(-1,0)$);  \coordinate (fsU) at ($(fs)+(0,1)$);
    \coordinate (ftL) at ($(ft)+(-1,0)$);  \coordinate (ftU) at ($(ft)+(0,1)$);
    \coordinate (ps) at (intersection of Ma--Mb and fs--fsL); %
    \coordinate (qs) at (intersection of Ma--Mb and fs--fsU); %
    \coordinate (pt) at (intersection of Ma--Mb and ft--ftL); %
    \coordinate (qt) at (intersection of Ma--Mb and ft--ftU); %
    \coordinate (rs) at (intersection of Na--Nb and fs--fsL); %
    \coordinate (rt) at (intersection of Na--Nb and ft--ftL); %
    \coordinate (vt) at (intersection of Na--Nb and ft--ftU); %
    \coordinate (es) at ($(ps)+(-0.6,0)$); %
    \coordinate (et) at ($(pt)+(-0.6,0)$); %
    \def\ybot{5.0}%
    \path (4.6,3.9) rectangle (18.5,13.2); %
    \draw ($(Ma)!0.05!(Mb)$) -- ($(Ma)!0.88!(Mb)$) node[above] {$\fmax$};
    \draw (Oa) -- ($(Oa)!1.05!(Ob)$) node[right] {$f_0$};
    \draw (Na) -- ($(Na)!0.93!(Nb)$) node[right] {$\fmin$};
  }%
  \begin{minipage}[b]{0.5\textwidth}
    \centering
    \begin{tikzpicture}[pushfig]
      \pushgeometry
      \draw[sig] (es) -- (fs) -- (fs |- 0,\ybot) node[below] {$L_\sigma$};
      \draw[tau] (et) -- (ft) -- (ft |- 0,\ybot) node[below] {$L_\tau$};
      \draw[push] (fs) -- (qs);
      \draw[push] (ft) -- (qt);
      \draw[bracket]
        ($(ps)+0.15*(n)$) -- ($(ps)+0.45*(n)$)
          -- node[pos=0.8, above, sloped] {$I_\sigma$}
        ($(qs)+0.45*(n)$) -- ($(qs)+0.15*(n)$);
      \draw[bracket, dashpat]
        ($(pt)+0.15*(n)$) -- ($(pt)+0.95*(n)$)
          -- node[above, sloped] {$I_\tau$}
        ($(qt)+0.95*(n)$) -- ($(qt)+0.15*(n)$);
      \node[ptdot, label={[lblsig]135:$f_0(\sigma)$}] at (fs) {};
      \node[ptdot, label={[lbl]-30:$f_0(\tau)$}]   at (ft) {};
    \end{tikzpicture}

    (a)
  \end{minipage}%
  \begin{minipage}[b]{0.5\textwidth}
    \centering
    \begin{tikzpicture}[pushfig]
      \pushgeometry
      \draw[bracket]
        ($(ps)+0.15*(n)$) -- ($(ps)+0.45*(n)$)
          -- node[above, sloped] {$I_\sigma\cap I_\tau$}
        ($(qt)+0.45*(n)$) -- ($(qt)+0.15*(n)$);
      \draw[guide] (qt) -- (ft |- fs);
      \draw[guide] (ps) -- (ps |- ft);
      \draw[sig] (es) -- (ft |- fs);
      \draw[tau] (ps |- ft) -- (ft) -- (ft |- 0,\ybot);
      \draw[push] (fs) -- (rs);
      \draw[push] (ft) -- (rt);
      \draw[bracket, dashpat]
        ($(vt)+0.15*(nn)$) -- ($(vt)+0.45*(nn)$)
          -- node[below, sloped] {$\fmin(\tau)$}
        ($(rt)+0.45*(nn)$) -- ($(rt)+0.15*(nn)$);
      \node[ptdot, label={[lblsig]135:$f_0(\sigma)$}] at (fs) {};
      \node[ptdot, label={[lbl]-30:$f_0(\tau)$}]   at (ft) {};
      \node[ptdot, label={[lbl]-30:$\fmin(\sigma)$}] at (rs) {};
    \end{tikzpicture}

    (b)
  \end{minipage}
  \caption{Illustration of the proof of Lemma~\ref{lem:restriction_property}.}
  \label{fig:restriction_proof}
\end{figure}

\subparagraph{Realizing the predicates}
Constructing the perfect tiebreaker works similarly to the PHT case,
just simpler: we sort the simplices of $K$ first by their order
along $\ellmax$, and in case of a tie, by their order along $\ellmin$.
If two simplices are equal along both, Lemma~\ref{lem:restriction_property}
implies equality in the whole family, and we can order them arbitrarily
(sorting faces before cofaces). It is simple to see that the obtained
tiebreaker is perfect for $\F$.

With the tiebreaker constructed, the test $\sigma\prec_\F\tau$ boils down
to comparing $\sigma$ and $\tau$ along $\ellmax$ and $\ellmin$,
again using Lemma~\ref{lem:restriction_property}.

\section{Computational results}\label{sec:experiments}
We implemented and tested our general framework from Section~\ref{sec:family} as well as both application scenarios from Section~\ref{sec:applications} in a prototype.\footnote{The implementation is available at \url{https://drive.google.com/file/d/1YFqt2gsmIJPPukXu4HAlmx4fNYsEHZAD/view}. The archive also contains the logs and cumulative plots of all runs and pictures of all tested instances.} For comparison, we implemented a baseline approach without preprocessing. It handles queries in the same way on the input matrix directly so it does not benefit from $\F$-reduction, $\F$-clearing or $\F$-apparent pairs. This baseline is slightly better than a direct implementation using the PHAT library~\cite{phat_paper} on all test instances, due to slightly improved memory management. All experiments were performed single-threaded on a Mac mini (2024) with an Apple M4 chip (10-core CPU) and 16\,GB RAM, running macOS 27.2.1.

\subparagraph{Implementational details}
During preprocessing the implementation finds the pivot set of a column by iterating over its non-zero entries and keeping track of the current maximal elements. Each new entry only has to be compared to these maximal elements. Although the worst-case cost is quadratic in the size of the column, in practice only a small number of maximal elements need to be maintained at any given time.

For a query $f \in \F$, the first pivot of a column is found by comparing the elements of its final pivot set, which was computed during preprocessing. Only when a column needs to be further reduced is it loaded into a bit-tree, which is also the default setting for PHAT.

\subparagraph{Datasets}

\begin{figure}[tb]
  \centering
  \newcommand{\shape}[2]{\includegraphics[height=#1]{shapes_fig/#2}}
  \shape{2.2cm}{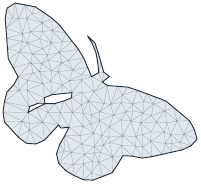}\hfill\shape{2.2cm}{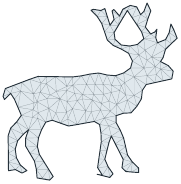}\hfill
  \shape{2.2cm}{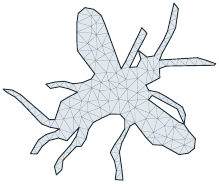}\hfill\shape{2.2cm}{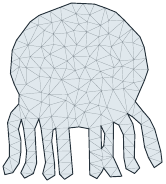}\hfill
  \shape{2.2cm}{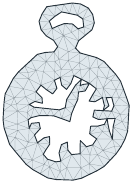}\hfill\shape{2.2cm}{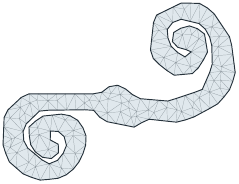}

  \bigskip
  \shape{3cm}{butterfly_1k}\hfill\shape{3cm}{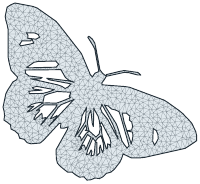}\hfill
  \shape{3cm}{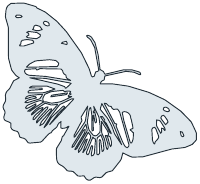}\hfill\shape{3cm}{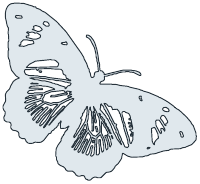}
  \caption{The six selected shapes at their smallest size and one shape at increasing sizes.}
  \label{fig:shapes}
\end{figure}

\begin{figure}[tb]
  \centering
  \newcommand{\shape}[1]{\includegraphics[height=2.6cm]{shapes_fig/#1}}
  \shape{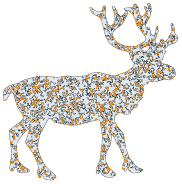}\hfill\shape{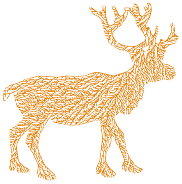}\hfill
  \shape{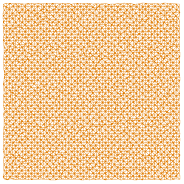}\hfill
  \shape{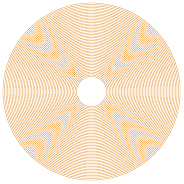}\hfill\shape{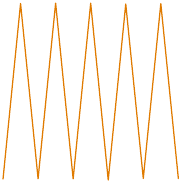}
  \caption{More challenging complexes, including a spanning tree, concentric 200-gons and a comb with 9\,999 edges (only first 10 visualized). Edges not contained in a triangle are orange.}
  \label{fig:hard-shapes}
\end{figure}

The simplicial complexes embedded in $\R^2$ are built from the dataset described in~\cite{latecki2000shape} which consists of silhouettes of shapes. We obtained it from~\cite{mpeg7_ce_shape1_data}. Six selected shapes were turned into planar complexes by a triangulation of points inside the silhouettes. The resulting complexes range from connected with no holes to disconnected with many holes and the sizes range between 1k, 5k, 20k, 100k, and 1M simplices. As the simplex count grows, connected components or holes may emerge or vanish, see \cref{fig:shapes}. 
We also created more challenging complexes, some visualized in \cref{fig:hard-shapes}. 
Each of these has many unfilled cycles or many local minima. The first property creates columns that reduce to zero but are not apparent (edges that close a cycle), the second creates many positive persistence pairs. Both properties are sensitive to the chosen direction. In total, 39 planar complexes were tested.

\begin{figure}[tb]
  \centering
  \includegraphics[width=\textwidth]{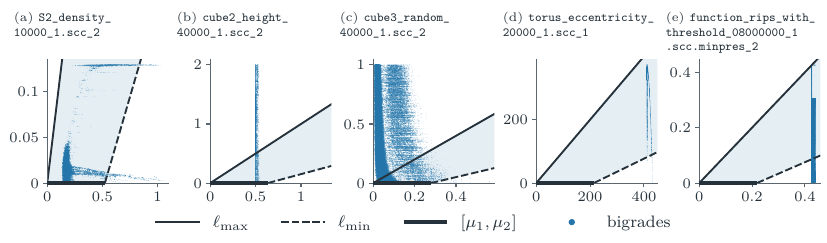}
  \caption{The initial boxes of five minimal presentations.}
  \label{fig:boxes}
\end{figure}

The minimal presentations are taken from~\cite{minpres_benchmarks}, consisting of minimal presentations of common bifiltrations, such as function-Delaunay, function-Rips and multicover bifiltrations, and of randomly generated non-geometric instances. We ran our program on all suitable minimal presentations of the dataset, in total 1\,254 instances. If necessary, we translate the bigrades along the diagonal into the upper-right quadrant. For each minimal presentation, we select the initial box of slices to mimic boxes that the matching distance approximation in~\cite{kn-matching} commonly picks: Let $\mu_{\max}$ be the maximal $x$-value of any bigrade of the given presentation. The initial box is then $[0, \frac{\mu_{\max}}{2}] \times [0.414, 1]$, so that the angle of the slope of a slice in the box ranges between $\frac{\pi}{8}$ and $\frac{\pi}{4}$. \cref{fig:boxes} shows five examples.

\subparagraph{Comparison}
The pipeline consists of two steps, preprocessing and queries. For the PHT application, the preprocessing input consists of a planar simplicial complex as above and a parameter $t \geq 3$ that decides the number of short arcs in which $\Sph^1$ is split. E.g., $t = 3$ splits $\Sph^1$ into $[0,\frac{2 \pi}{3}], [\frac{2 \pi}{3},\frac{4 \pi}{3}]$ and $[\frac{4 \pi}{3}, 2 \pi]$. The output is a custom binary file encoding the $t$ preprocessed matrices, called the \emph{$P$-file} from now on. The same principle applies for preprocessing a minimal presentation. Here one additionally has to choose the initial box $[\mu_1, \mu_2] \times [\lambda_1, \lambda_2]$ and the parameter $t$ splits $[\mu_1, \mu_2]$ and $[\lambda_1, \lambda_2]$ into $t$ equidistant intervals giving $t^2$ sub-boxes. We looked at $t \in \{4, 8, 16\}$ for the planar complexes and $t \in \{1,2,4\}$ for the minimal presentations. The second part of the pipeline computes a stream of queries given the $P$-file from preprocessing. We chose 200 uniformly distributed random queries, i.e., directions on $\Sph^1$ and slices in the initial box, respectively.

\begin{figure}[tb]
  \centering
  \includegraphics[width=\textwidth]{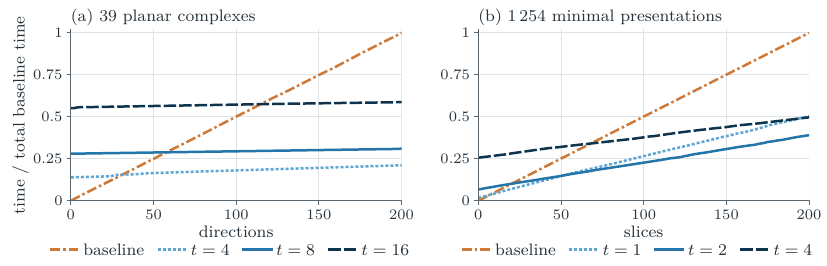}
  \caption{Median cumulative time across all instances, relative to the total time of the baseline.}
  \label{fig:results-median}
\end{figure}

\begin{figure}[tb]
  \centering
  \includegraphics[width=\textwidth]{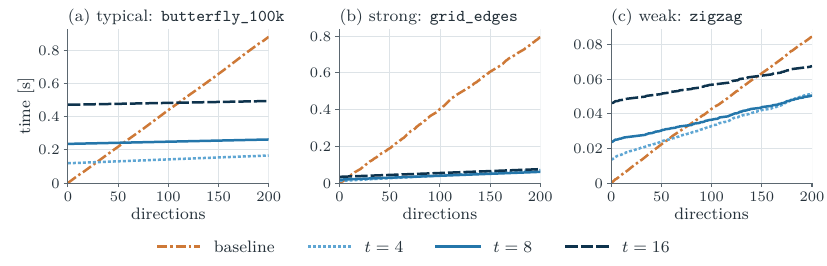}
  \caption{Cumulative time on three planar complexes of \cref{fig:shapes,fig:hard-shapes}.}
  \label{fig:results-pht}
\end{figure}

\begin{figure}[tb]
  \centering
  \includegraphics[width=\textwidth]{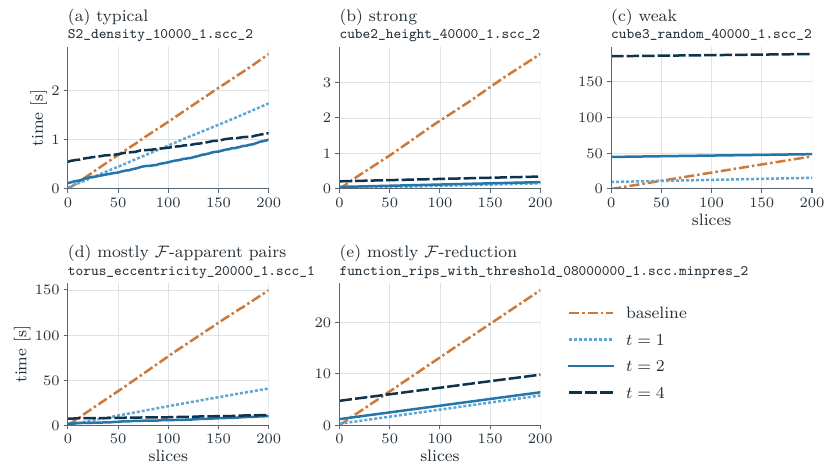}
  \caption{Cumulative time on five presentations of \cref{fig:boxes}.}
  \label{fig:results-presentations}
\end{figure}

\begin{figure}[tb]
  \centering
  \includegraphics[width=\textwidth]{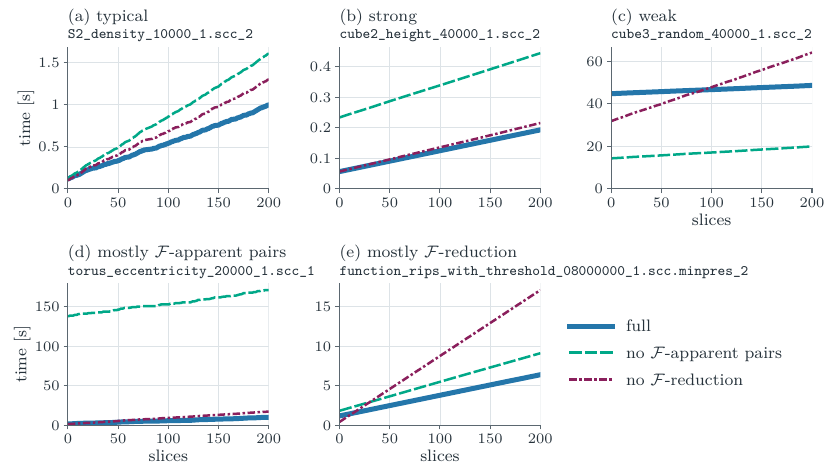}
  \caption{Our method (full) compared against no $\F$-apparent pairs and no $\F$-reduction at $t=2$ on the five presentations of \cref{fig:results-presentations}.}
  \label{fig:ablation}
\end{figure}

We applied our program to the 39 planar complexes and the 1\,254 minimal presentations. The cumulative time of our method includes preprocessing, writing and loading the $P$-file, and all queries. It does not include the time to read the input file. For the baseline we only measure the queries. Because running times differ greatly between instances, we divide the cumulative time after each query by the total time of the baseline on the same instance. \cref{fig:results-median} shows the median of these ratios. It confirms the expected behavior: a larger $t$ generally makes queries cheaper but preprocessing more expensive. Considering the queries alone, the median speed-up over the baseline is $14.2$ for $t = 4$, $22.6$ for $t = 8$ and $26.4$ for $t = 16$ on the planar complexes and $2.1$ for $t = 1$, $3.3$ for $t = 2$ and $4.2$ for $t = 4$ on the minimal presentations.
\cref{fig:results-pht,fig:results-presentations} show single instances for both applications. Each shows one instance (\emph{typical}) for which $t = 8$, respectively $t = 2$, behaves similarly to the median in \cref{fig:results-median}, and one outlier in each direction (\emph{strong} and \emph{weak}). Cases like the weak instance are rare for presentations: for $t=2$, the total time of the baseline is faster on only 20 of the 1\,254 instances. For the minimal presentations, we additionally show one instance that profits mostly from $\F$-apparent pairs and one that profits mostly from $\F$-reduction. This is further analyzed in \cref{fig:ablation}.

\begin{figure}[tb]
  \centering
  \includegraphics[width=\textwidth]{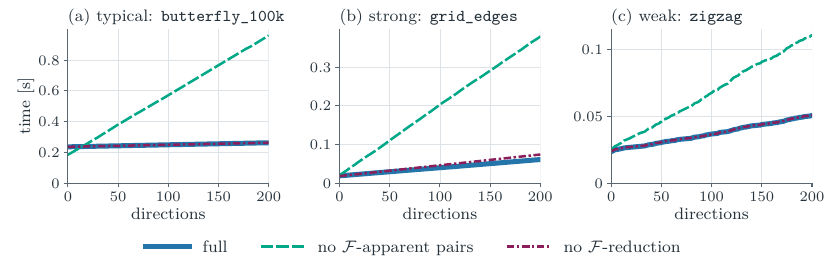}
  \caption{Our method (full) compared against no $\F$-apparent pairs and no $\F$-reduction at $t=8$ on the three planar complexes of \cref{fig:results-pht}.}
  \label{fig:ablation-pht}
\end{figure}

\subparagraph{The effect of $\F$-reduction and $\F$-apparent pairs}
How much of the performance gain comes from $\F$-reduction and $\F$-apparent pairs differs between applications. For the PHT it is clear that $\F$-apparent pairs contribute the most to fast queries, see \cref{fig:ablation-pht}.
For the minimal presentations, it is more instance-dependent, see \cref{fig:ablation}. A typical instance profits from both optimizations.

\section{Conclusion}\label{sec:conclusion}
Our experiments show great promise that the shared reduction
on a family of filtrations improves the computational performance
in both presented application scenarios. We plan to integrate
our approach into the approximation algorithm for computing
the matching distance by Kerber and Nigmetov next to evaluate
its full potential. It would also be interesting to compare our method
to the approach taken in RIVET~\cite{rivet}, where all combinatorial barcodes
of the family of slices are precomputed, for the purpose of faster visualization.

For PHT, the case of planar shapes is only a first step. An extension
to the case of three- and higher-dimensional shapes would be the next step,
also because accurate approximations tend to require more samples,
in which case our approach brings more benefit. We point out that our
approach exposed in Section~\ref{sec:pht} does not readily generalize
to higher dimensions, and an efficient algorithm for that scenario
is a topic of further work.

Another topic left out so far is parallelization.
The question of how a straightforward multi-core approach
(just parallelizing the computation of $f$-barcodes with no preprocessing)
or contemporary GPU approaches~\cite{futhark_ph,ripser_plusplus,glisse_gpu_cubical} compare with our approach is left for future work.
Furthermore, our approach requires computing several preprocessed matrices
(e.g., one per angular sector in the PHT), and these computations can
be parallelized as well. In fact, the size of the sectors can be adapted
to the number of available cores. On top of that,
our queries still admit parallel execution on the preprocessed
matrix in a natural way.

\FloatBarrier %
\bibliographystyle{plainurl}%
\bibliography{refs_intervalreduction}

\section*{AI Statement}

The prototypical implementation has been written with the assistance of Claude Code under our guidance and review. Claude Code also wrote the scripts that run the benchmarks, helped to evaluate the experiments and was used to generate the figures of the paper. We verified that the implementation follows the algorithms of this paper.

\appendix

\section{Pseudo-Code}\label{app:pseudo}

Algorithm~\ref{alg:gen-red-III} shows the pseudo-code
of our most efficient version of preprocessing. We describe informally
the process of finding all apparent pairs instead of providing pseudo-code
for this step as well: we
mark all row indices as unmarked. We also maintain a set of candidate
apparent pairs, initially empty. That set is indexed by the first entry,
so that for a lookup with index $i$, the candidate pair $(i,j)$ can be
reported quickly (or that there is no such pair).

We traverse the matrix from left to right. For a column $k$,
we traverse its row indices. Let $i$ be one such index. If there is a candidate
$(i,j)$, we check whether $\sigma_j\prec_\F\sigma_k$. If not, we remove
the candidate pair $(i,j)$. If $i$ is unmarked, and the pivot set
of column $k$ is $\{i\}$, we add the pair $(i,k)$ as candidate. Finally,
we set $i$ as marked. When all columns were searched, the remaining
candidates are the apparent pairs.

For the clearing procedure, we traverse the matrix again. Whenever a column $k$
has a row index $i$ such that $(i,j)$ is apparent and $j\neq k$, we add
$M_j$ to $M_k$.

\begin{algorithm}[H]
  \caption{$\F$-reduction with optimizations}\label{alg:gen-red-III}
  \KwIn{the boundary matrix $\partial$ of $K$, sorted by $\tbreak$}
  \KwOut{a partially reduced matrix $M$ and the set $A$ of $\F$-apparent pairs of $\partial$}
  $M\gets\partial$\;
  Compute the set $A$ of $\F$-apparent pairs in $\partial$\;
  Clear out row $i$ of $M$ for all $(i,j) \in A$\;
  \For{each $(i,j)\in A$}{
    $M_i\gets 0$\tcp*{clearing}
    Remove row $i$ and column $M_j$ from $M$\;
  }
  \For{$d = \dim K$ \KwTo $1$}{
    \For{each column $M_j\neq 0$ such that $\sigma_j$ is a $d$-simplex, in increasing order}{
      reduce $M_j$ as in \cref{alg:gen-red-I}\;
      \If{$M_j\neq 0$ and $\low_\F(M_j)=\{i\}$}{
        $M_i\gets 0$\tcp*{clearing}
      }
    }
  }
\end{algorithm}

\begin{algorithm}[H]
  \caption{$f$-reduction}\label{alg:f-red}
  \KwIn{A function $f \in \F$ and the output $(M,A)$ of \cref{alg:gen-red-III}}
  \KwOut{The $f$-barcode}
  $P\gets\emptyset$\;
  Reorder the rows and columns in $M$ w.r.t. $<_f$\;
  \For{$d = \dim K$ \KwTo $1$}{
    \For{each $d$-simplex $\sigma_j$ in $M$ in the order $<_f$}{
      \While{$M_j\neq 0$ and there exists $M_i$ with $i<j$ and $\low_{<_f}(M_i)=\low_{<_f}(M_j)$}{
        $M_j \leftarrow M_j + M_i$\;
      }
      \If{$M_j \neq 0$}{
        $p\gets \low_{<_f}(M_j)$\;
        $P \leftarrow P \cup \{(p , j)\}$\;
        $M_p\gets 0$\tcp*{clearing}
      }
    }
  }
  $E \gets \{p \in \{1,\ldots,n\} : \text{$p$ occurs in no pair of $P \cup A$}\}$\;
  $B\gets\{[f(\sigma_i),f(\sigma_j)) : (i,j)\in P\}\uplus \{[f(\sigma_i),\infty) : i\in E\}$\tcp*{Bars from $M$}
  \Return $B\uplus \{[f(\sigma_i),f(\sigma_j)) : (i,j)\in A\}$\tcp*{Bars from apparent pairs}
\end{algorithm}

\section{Pivot set elements that are nowhere pivots}\label{app:family}
Consider a complex consisting of one triangle and its faces.
Let $x$, $y$, $z$ denote the edges of the triangle.
Let $\F=\{f_1,f_2\}$ with $x<_{f_1}y <_{f_1} z$ and $z<_{f_2} y <_{f_2} x$.
$\prec_\F$ is empty here, so the pivot set of the triangle column
is $\{x,y,z\}$. However, $y$ is neither the pivot of $f_1$ nor $f_2$.

\section{Proof of Lemma~\ref{lem:restriction_property}}\label{app:applications}
  By definition of $\prec_\F$, it suffices to show that $\fmin(\sigma)\leq\fmin(\tau)$ and $\fmax(\sigma)\leq\fmax(\tau)$ is equivalent to $f(\sigma)\leq f(\tau)$ for all $f\in\F$. The ``$\Leftarrow$'' direction is clear.

For ``$\Rightarrow$'', let $\sigma$, $\tau$ be such that 
$\fmin(\sigma)\leq\fmin(\tau)$ and $\fmax(\sigma)\leq\fmax(\tau)$.
Clearly, if $g(\sigma)\leq g(\tau)$, then $f(\sigma)\leq f(\tau)$
for all $f\in\F$ and we are done. So, we can assume that $g(\sigma)$
and $g(\tau)$ are incomparable. The \emph{join} of $g(\sigma)$
and $g(\tau)$ is the unique smallest point $j$ in $\R^2$ such that
both $g(\sigma)\leq j$ and $g(\tau)\leq j$. It is then simple to verify
that for any $f\in\F$,
$f(\sigma)=f(\tau)$ if and only if the slice of $f$ passes through the join.

Assume for a contradiction that there is some $f_0$
with $f_0(\sigma)>f_0(\tau)$, but $\fmin(\sigma)\leq\fmin(\tau)$ and $\fmax(\sigma)\leq\fmax(\tau)$. Now we argue by continuity: take a path of lines
from $\fmax$ to $f_0$, first strictly increasing the origin along the $x$-axis,
  and then strictly decreasing the slope. In between $\fmax$ and $f_0$,
  by the intermediate value theorem, there must be a line $f'$ for which
  $f'(\sigma)=f'(\tau)$ ($f'=\fmax$ is possible). With the same construction,
  we construct a path of lines from $f_0$ to $\fmin$ and find another line
  $f''$ with $f''(\sigma)=f''(\tau)$.
  The conditions imply that both $f'$ and $f''$ must contain the join
  of $\sigma$ and $\tau$.
  However, the way that the paths
  were constructed, no two lines in the path share any point in $P$ (except
  at the $x$-axis), a contradiction.

\section{Details on the tiebreaker for the PHT}\label{app:pht}

From the main text we know that the lexicographic sort $(h_a(\sigma), h_b(\sigma), h_b(A_\sigma), h_a(B_\sigma))$ sorts pairs as in \cref{fig:pht-slopes} correctly. The only simplex pairs $(\sigma, \tau)$ that remain unsorted are those where $h_b(A_\sigma) = h_b(A_\tau)$ and $h_a(B_\sigma) = h_a(B_\tau)$. As two different vertices may only tie once on the arc, this forces $A_\sigma = A_\tau =: A$ and $B_\sigma = B_\tau =: B$. For this configuration, two things may happen. 
\begin{itemize}
  \item If $A = B$, the same vertex curve must be maximal throughout the arc for both simplices. So $\sigma$ and $\tau$ may be ordered arbitrarily if their dimensions are equal, cf.~\cref{fig:pht-same}.
  \item Otherwise $A \neq B$, so that $\sigma$ and $\tau$ share the edge $AB$. The only way in which $\sigma$ may lie strictly below $\tau$ is if $\tau$ is a triangle whose third vertex is highest at the direction $\omega' \in I$ in which $A$ and $B$ tie as illustrated in \cref{fig:pht-edge}.
\end{itemize}
\begin{figure}[tb]
  \centering
  \begin{tikzpicture}[line cap=round, font=\footnotesize, >={Stealth[length=3.5pt]},
      env/.style={line width=1.3pt},
      vc/.style={thin}, vcd/.style={thin, dash pattern=on 2pt off 1.5pt},
      sup/.style={densely dotted},
      chk/.style={circle, fill, inner sep=1.1pt}]
    \begin{scope}
      \coordinate (A) at (1.8,1.8); \coordinate (C) at (1.65,0.55);
      \coordinate (D) at (1.25,0.65); \coordinate (E) at (0.55,0.8);
      \draw[sup] (A) -- (1.8,0.1); %
      \draw[sup] (A) -- ++(210:1.85); %
      \draw[thick] (A) -- (D) -- (E) -- cycle;
      \draw[thick, dash pattern=on 3.5pt off 2pt] (A) -- (C);
      \node[chk, label={above:$A$}] at (A) {};
      \foreach \p in {C,D,E} \node[chk] at (\p) {};
      \node at (1.15,1.0) {$\tau$};
      \node at (1.92,0.75) {$\sigma$};
      \begin{scope}[shift={(-0.2,0.1)}] %
        \draw[->] (0,0) -- (0:0.7) node[right] {$a$};
        \draw[->] (0,0) -- (120:0.7) node[left] {$b$};
        \draw (0:0.3) arc[start angle=0, end angle=120, radius=0.3];
        \node at (60:0.48) {$I$};
      \end{scope}
      \node at (0.8,-0.6) {(a)};
    \end{scope}
    \begin{scope}[xshift=4.0cm, x=0.025cm, y=0.85cm, shift={(0,-0.2)}]
      \begin{scope}
        \clip (0,0.2) rectangle (120,2.75);
        \draw[vcd, domain=0:120, samples=60] plot (\x, {1.65*cos(\x)+0.55*sin(\x)});
        \draw[vc,  domain=0:120, samples=60] plot (\x, {1.25*cos(\x)+0.65*sin(\x)});
        \draw[vc,  domain=0:120, samples=60] plot (\x, {0.55*cos(\x)+0.8*sin(\x)});
        \draw[env, domain=0:120, samples=80] plot (\x, {1.8*cos(\x)+1.8*sin(\x)});
      \end{scope}
      \draw (0,0.2) -- (120,0.2);
      \foreach \t/\l in {0/a, 120/b}
        \draw (\t,0.26) -- (\t,0.14) node[below] {$\l$};
      \node[above] at (45,2.55) {$A$};
      \node[right] at (120,0.659) {$h_\omega(\sigma)=h_\omega(\tau)$};
      \node at (60,-0.506) {(b)};
    \end{scope}
  \end{tikzpicture}
  \caption{(a) An edge $\sigma$ and a triangle $\tau$ with $A_\sigma=B_\sigma=A_\tau=B_\tau=A$. All other vertices lie in the wedge below the dotted level lines of $h_a$ and $h_b$ through $A$. (b) The curves of all vertices stay below the curve of $A$ on all of $I$.}
  \label{fig:pht-same}
\end{figure}
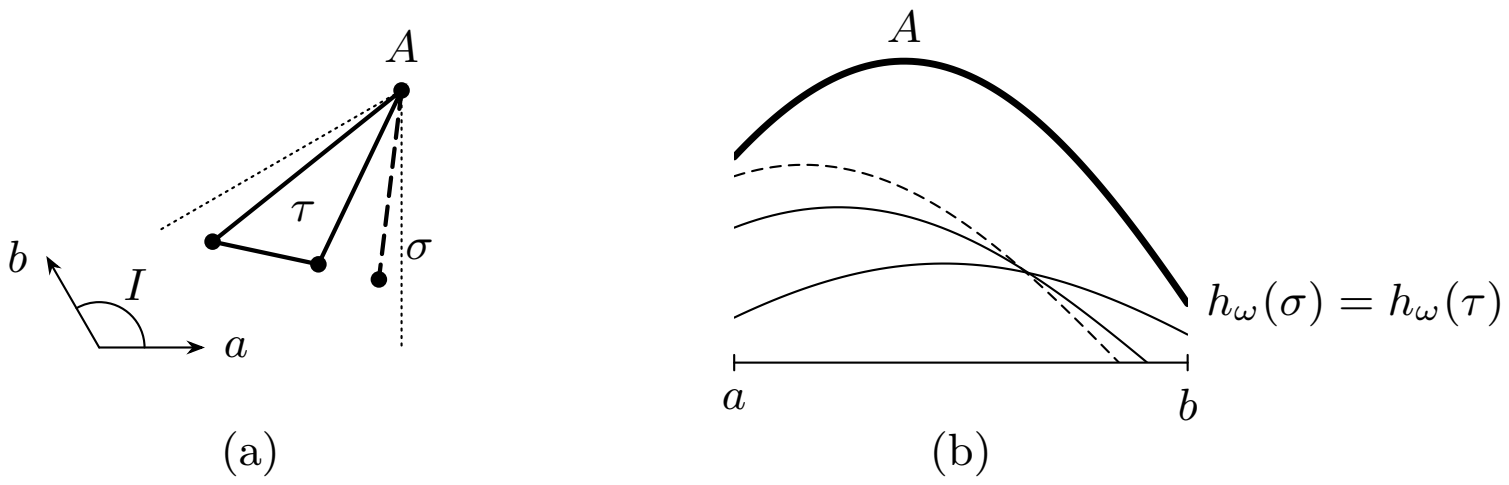
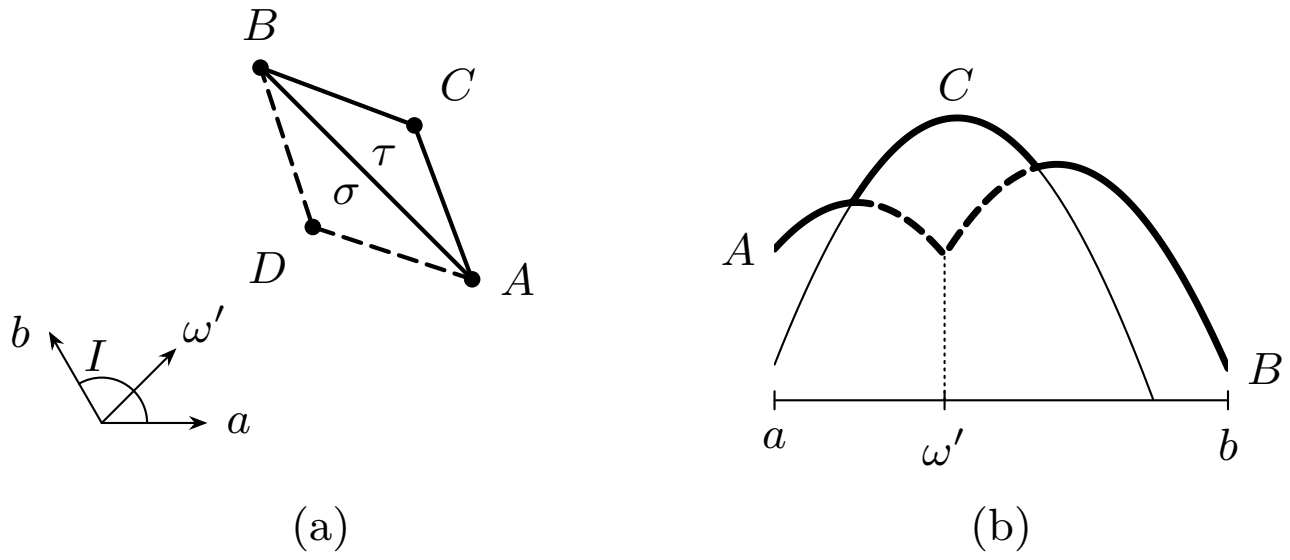
\begin{figure}[tb]
  \centering
  \begin{tikzpicture}[line cap=round, font=\footnotesize, >={Stealth[length=3.5pt]},
      env/.style={line width=1.3pt},
      envd/.style={line width=1.3pt, dash pattern=on 3.5pt off 2pt},
      vc/.style={thin},
      chk/.style={circle, fill, inner sep=1.1pt}]
    \begin{scope}
      \coordinate (A) at (2,0.8);         \coordinate (B) at (0.6,2.2);
      \coordinate (C) at (1.618,1.818);   \coordinate (D) at (0.946,1.146);
      \draw[thick] (A) -- (C) -- (B);
      \draw[thick, dash pattern=on 3.5pt off 2pt] (A) -- (D) -- (B);
      \draw[thick] (A) -- (B);
      \node[chk, label={right:$A$}] at (A) {};
      \node[chk, label={above:$B$}] at (B) {};
      \node[chk, label={above right:$C$}] at (C) {};
      \node[chk, label={below left:$D$}] at (D) {};
      \node at (1.42,1.62) {$\tau$};
      \node at (1.17,1.36) {$\sigma$};
      \begin{scope}[shift={(-0.45,-0.15)}] %
        \draw[->] (0,0) -- (0:0.7) node[right] {$a$};
        \draw[->] (0,0) -- (45:0.7) node[above right, inner sep=1pt] {$\omega'$};
        \draw[->] (0,0) -- (120:0.7) node[left] {$b$};
        \draw (0:0.3) arc[start angle=0, end angle=120, radius=0.3];
        \node at (95:0.45) {$I$};
      \end{scope}
      \node at (1.0,-0.85) {(a)};
    \end{scope}
    \begin{scope}[xshift=4.0cm, x=0.025cm, y=2.0cm, shift={(0,-1.5)}]
      \begin{scope}
        \clip (0,1.5) rectangle (120,2.6);
        \draw[vc, domain=0:120, samples=60] plot (\x, {1.618*cos(\x)+1.818*sin(\x)});
        \draw[env, domain=0:120, samples=150]
          plot (\x, {max(2*cos(\x)+0.8*sin(\x), 0.6*cos(\x)+2.2*sin(\x), 1.618*cos(\x)+1.818*sin(\x))});
        \draw[envd, domain=20.6:69.4, samples=60]
          plot (\x, {max(2*cos(\x)+0.8*sin(\x), 0.6*cos(\x)+2.2*sin(\x))});
      \end{scope}
      \draw (0,1.5) -- (120,1.5);
      \draw[densely dotted] (45,1.5) -- (45,1.98);
      \foreach \t/\l in {0/a, 45/\omega', 120/b}
        \draw (\t,1.53) -- (\t,1.47) node[below] {$\l$};
      \node[left]        at (0,2.0)    {$A$};
      \node[above]       at (48,2.43)  {$C$};
      \node[right]       at (120,1.605) {$B$};
      \node at (60,1.075) {(b)};
    \end{scope}
  \end{tikzpicture}
  \caption{(a) Two triangles $\sigma$ and $\tau$ with $A_\sigma=A_\tau=A$ and $B_\sigma=B_\tau=B$. The curves of $A$ and $B$ tie at $\omega'\in I$. (b) The envelopes coincide except around $\omega'$, where the curve of the third vertex $C$ of $\tau$ rises above those of $A$ and $B$. Thus $h_{\omega'}(\sigma)<h_{\omega'}(\tau)$ and $\sigma$ lies strictly below $\tau$.}
  \label{fig:pht-edge}
\end{figure}
From this we see that sorting simplices lexicographically by 
\begin{equation*}
  (h_a(\sigma), h_b(\sigma), h_b(A_\sigma), h_a(B_\sigma), h_{\omega'}(\sigma), \dim(\sigma))
\end{equation*}
and breaking remaining ties arbitrarily yields a perfect tiebreaker. Note also that $\omega'$ never has to be computed explicitly: the second last entry is compared only for simplices sharing the same edge $AB$, and here all that matters is whether $\sigma$ has a vertex $c$ lying on the side of the line through $A$ and $B$ toward which $\omega'$ points. This is a single orientation test on $(A,B,c)$.

\typeout{get arXiv to do 4 passes: Label(s) may have changed. Rerun}
\end{document}

%% file: pht_fig/pht_figure.tikz
\definecolor{ink}{HTML}{26323B}
\definecolor{blue}{HTML}{2476AA}
\definecolor{orange}{HTML}{CE7937}
\definecolor{gray}{HTML}{B5C0C8}
\begin{tikzpicture}[x=.75cm,y=.75cm,>=stealth,edge/.style={ink,line width=.85pt},guide/.style={gray,densely dotted,line width=.35pt},bar/.style={line width=1.3pt}]
\def\shape{\coordinate (a) at (0,0);\coordinate (b) at (1,2);\coordinate (c) at (2,.6);\coordinate (d) at (3,2.6);\coordinate (e) at (4,.2);
\draw[edge] (a)--(b)--(c)--(d)--(e) (b)--(d);
\foreach \p in {a,b,c,d,e}{\fill[ink] (\p) circle (1.6pt);}
\foreach \p in {a,c,e}{\node[below=3pt] at (\p) {$\p$};}
\foreach \p in {b,d}{\node[above=3pt] at (\p) {$\p$};}}
\begin{scope}
\foreach \h in {0,.2,.6,2,2.6}{\draw[guide] (-.15,\h)--(5.85,\h);}
\shape
\draw[->,edge] (-.3,2.35)--(-.3,3.25) node[above] {$u$};
\draw[bar,blue,->] (4.55,0)--(4.55,3.3);
\fill[blue] (4.55,0) circle (1.8pt);
\draw[bar,blue] (4.95,.2)--(4.95,2.6) (5.35,.6)--(5.35,2);
\foreach \x/\y in {4.95/.2,5.35/.6}{\fill[blue] (\x,\y) circle (1.8pt);}
\foreach \x/\y in {4.95/2.6,5.35/2}{\draw[blue,line width=.7pt,fill=white] (\x,\y) circle (1.8pt);}
\draw[bar,orange,->] (5.85,2.6)--(5.85,3.3);
\fill[orange] (5.85,2.6) circle (1.8pt);
\node[blue] at (4.95,-.48) {$H_0$};\node[orange] at (5.85,-.48) {$H_1$};
\end{scope}
\begin{scope}[xshift=5.5cm]
\begin{scope}[cm={.9486832981,.3162277660,.3162277660,-.9486832981,(0,0)}]
\foreach \h/\r in {0/0,1.5811388301/-1.5811388301,2.0871032557/.0632455532,3.6682420858/-1.5178932769,3.8579782968/1.0751744045}{\draw[guide] (\h,\r)--(\h,2.2);}
\draw[bar,blue,->] (0,1.6)--(4.7,1.6);\fill[blue] (0,1.6) circle (1.8pt);
\draw[bar,orange,->] (3.6682420858,2.2)--(4.7,2.2);\fill[orange] (3.6682420858,2.2) circle (1.8pt);
\end{scope}
\node[blue,anchor=west] at (5.1,.05) {$H_0$};\node[orange,anchor=west] at (5.25,-.55) {$H_1$};
\shape
\draw[->,edge] (4,2.5)--(4.95,2.81623) node[right] {$v$};
\end{scope}

\begin{scope}[xshift=10.7cm]
\foreach \x in {0,1,2,3,4}{\draw[guide] (\x,-1.25)--(\x,3.05);}
\shape
\draw[->,edge] (4,2.5)--(4.95,2.5) node[right] {$w$};
\draw[bar,blue,->] (0,-.75)--(4.7,-.75);
\fill[blue] (0,-.75) circle (1.8pt);
\draw[bar,orange,->] (3,-1.2)--(4.7,-1.2);
\fill[orange] (3,-1.2) circle (1.8pt);
\node[blue,anchor=west] at (4.9,-.75) {$H_0$};
\node[orange,anchor=west] at (4.9,-1.2) {$H_1$};
\end{scope}
\end{tikzpicture}

%% file: slice_fig/slice_figure.tikz
\definecolor{sliceBlue}{HTML}{2476AA}
\definecolor{simplexInk}{HTML}{26323B}
\definecolor{faceFill}{HTML}{E0E8ED}
\definecolor{pushGray}{HTML}{AEBBC3}
\definecolor{faceOrange}{HTML}{CE7937}
\begin{tikzpicture}[font=\scriptsize, line cap=round,line join=round,
  edge/.style={draw=simplexInk,line width=.8pt},
  push/.style={draw=pushGray,dashed,line width=.55pt},
  slice/.style={draw=sliceBlue,line width=1.2pt},
  grade/.style={circle,fill=simplexInk,inner sep=1.5pt},
  pushed/.style={circle,draw=sliceBlue,fill=white,inner sep=1.7pt,line width=.7pt}]

\def\subcomplex#1#2#3{%
\pgfmathtruncatemacro{\present}{(#1>=.9-.00001)&&(#2*#1+#3>=.5-.00001)}\ifnum\present=1 \fill[faceFill] (0,0)--(.85,1.35)--(1.8,0)--cycle;\fi
\pgfmathtruncatemacro{\present}{(#1>=.2-.00001)&&(#2*#1+#3>=.3-.00001)}\ifnum\present=1 \draw[edge] (0,0)--(.85,1.35);\fi
\pgfmathtruncatemacro{\present}{(#1>=.5-.00001)&&(#2*#1+#3>=.5-.00001)}\ifnum\present=1 \draw[edge] (.85,1.35)--(1.8,0);\fi
\pgfmathtruncatemacro{\present}{(#1>=.6-.00001)&&(#2*#1+#3>=.2-.00001)}\ifnum\present=1 \draw[edge] (0,0)--(1.8,0);\fi
\pgfmathtruncatemacro{\present}{(#1>=.8-.00001)&&(#2*#1+#3>=.7-.00001)}\ifnum\present=1 \draw[edge] (1.8,0)--(2.35,.85);\fi
\pgfmathtruncatemacro{\present}{(#1>=.1-.00001)&&(#2*#1+#3>=.1-.00001)}\ifnum\present=1 \fill[simplexInk] (0,0) circle[radius=2pt];\fi
\pgfmathtruncatemacro{\present}{(#1>=0-.00001)&&(#2*#1+#3>=.2-.00001)}\ifnum\present=1 \fill[simplexInk] (.85,1.35) circle[radius=2pt];\fi
\pgfmathtruncatemacro{\present}{(#1>=.4-.00001)&&(#2*#1+#3>=0-.00001)}\ifnum\present=1 \fill[simplexInk] (1.8,0) circle[radius=2pt];\fi
\pgfmathtruncatemacro{\present}{(#1>=.5-.00001)&&(#2*#1+#3>=.4-.00001)}\ifnum\present=1 \fill[simplexInk] (2.35,.85) circle[radius=2pt];\fi
}
\node[anchor=west,font=\small] at (0,7.45) {(a) Bigraded complex};
\node[anchor=west,font=\small] at (5.1,7.45) {(b) Push onto two slices};
\node[anchor=west,font=\small] at (12.7,7.45) {(c) Subcomplexes along the slices};
\begin{scope}[shift={(.4,1.65)},scale=1.35]
  \subcomplex{1.5}{1}{0}
  \node[below=5pt,align=center] at (0,0) {$a$\\$(0.1,0.1)$};
  \node[above=5pt,align=center] at (.85,1.35) {$b$\\$(0,0.2)$};
  \node[below=5pt,align=center] at (1.8,0) {$c$\\$(0.4,0)$};
  \node[above=5pt,align=center] at (2.35,.85) {$d$\\$(0.5,0.4)$};
  \node[left=3pt,align=center] at (.33,.72) {$ab$\\$(0.2,0.3)$};
  \node[align=center] at (1.75,.92) {$bc$\\$(0.5,0.5)$};
  \node[below=5pt,align=center] at (.9,0) {$ac$\\$(0.6,0.2)$};
  \node[right=4pt,align=center] at (2.12,.36) {$cd$\\$(0.8,0.7)$};
  \node[align=center] at (.87,.45) {$abc$\\$(0.9,0.5)$};
\end{scope}

\foreach \origin in {5.9,13.5}{
\begin{scope}[shift={(\origin,.45)},x=3.6cm,y=3.6cm]
\draw[thin] (-.15,-.22)--(1.6,-.22);
\draw[thin] (-.15,-.22)--(-.15,1.65);
\foreach \t in {0,.4,.8,1.2}{
\draw (\t,-.22)--(\t,-.235) node[below=2pt,font=\tiny] {\pgfmathprintnumber{\t}};
\draw (-.15,\t)--(-.165,\t) node[left=2pt,font=\tiny] {\pgfmathprintnumber{\t}};}
\node[below=15pt] at (.65,-.22) {$g_1$};\node[rotate=90] at (-.35,.75) {$g_2$};
\draw[sliceBlue,line width=1.2pt] (0,.4)--(1.15,1.55) node[above] {$\ell_1$};
\draw[faceOrange,line width=1.2pt] (0,.05)--(1.5,.95) node[right] {$\ell_2$};
\end{scope}}
\begin{scope}[shift={(5.9,.45)},x=3.6cm,y=3.6cm]
\foreach \x/\y in {.1/.1,0/.2,.4/0,.5/.4,.2/.3,.5/.5,.6/.2,.8/.7,.9/.5}{
\foreach \slope/\offset/\col in {1/.4/sliceBlue,.6/.05/faceOrange}{
\pgfmathsetmacro{\t}{max(\x,(\y-\offset)/\slope)}
\draw[\col,dashed,line width=.4pt,opacity=.65] (\x,\y)--(\t,{\slope*\t+\offset});
\draw[\col,fill=white,line width=.65pt] (\t,{\slope*\t+\offset}) circle[radius=1.6pt];}}
\foreach \x/\y/\label/\anchor in {.1/.1/a/north,0/.2/b/east,.4/0/c/north,.5/.4/d/east,.2/.3/ab/east,.5/.5/bc/north west,.6/.2/ac/north,.8/.7/cd/south,.9/.5/abc/west}{
\node[grade] at (\x,\y) {};\node[anchor=\anchor,inner sep=4pt] at (\x,\y) {$\label$};}
\end{scope}
\foreach \t in {.2,.4,.6,.8,1.05}{
\pgfmathsetmacro{\sx}{13.5+3.6*\t}\pgfmathsetmacro{\sy}{.45+3.6*(\t+.4)}
\draw[sliceBlue,fill=white] (\sx,\sy) circle[radius=1.8pt];
\draw[sliceBlue,line width=.55pt] (\sx,\sy)--++(-.3,.22);
\begin{scope}[shift={(\sx-.9,\sy+.3)},scale=.3]\subcomplex{\t}{1}{.4}\end{scope}
\node[sliceBlue,font=\tiny] at (\sx-.22,\sy+.85) {$t=\pgfmathprintnumber{\t}$};}
\foreach \t in {.2,.5,.85,1.2}{
\pgfmathsetmacro{\sx}{13.5+3.6*\t}\pgfmathsetmacro{\sy}{.45+3.6*(.6*\t+.05)}
\draw[faceOrange,fill=white] (\sx,\sy) circle[radius=1.8pt];
\draw[faceOrange,line width=.55pt] (\sx,\sy)--++(.25,-.2);
\begin{scope}[shift={(\sx+.25,\sy-.8)},scale=.3]\subcomplex{\t}{.6}{.05}\end{scope}
\node[faceOrange,font=\tiny] at (\sx+.6,\sy-1) {$t=\pgfmathprintnumber{\t}$};}
\end{tikzpicture}

%% file: p_polytope_fig/p_polytope.tikz
\definecolor{polyInk}{HTML}{26323B}
\definecolor{polyBlue}{HTML}{2476AA}
\definecolor{polyOrange}{HTML}{CE7937}
\definecolor{polyFill}{HTML}{E5EEF3}
\begin{tikzpicture}[x=.85cm,y=.85cm,font=\small,>=Stealth,
 boundary/.style={polyInk,line width=.9pt},
 sample/.style={polyBlue!65,line width=.65pt},
 push/.style={dashed,line width=.8pt},
 dot/.style={circle,inner sep=1.8pt,fill=polyInk}]
\def\region{%
 \fill[polyFill] (1,0)--(2.4,0)--(6.35,1.7775)--(6.35,5.65)--(5.185185,5.65)--cycle;
 \draw[->,polyInk!65] (0,0)--(6.6,0) node[right] {$r$};
 \draw[->,polyInk!65] (0,0)--(0,5.9) node[above] {$s$};
 \node[below left] at (0,0) {$0$};
 \draw[boundary,->] (1,0)--(5.185185,5.65);
 \draw[boundary,->] (2.4,0)--(6.35,1.7775);
 \draw[boundary,line width=1.3pt] (1,0)--(2.4,0);
 \foreach \x in {1,2.4}{\fill[polyInk] (\x,0) circle (1.7pt);}
 \node[below=4pt] at (1,0) {$\mu_1$};
 \node[below=4pt] at (2.4,0) {$\mu_2$};}
\begin{scope}
 \region
 \draw[sample,->] (1.3,0)--(6.35,5.555);
 \draw[sample,->] (1.75,0)--(6.35,3.68);
 \draw[sample,->] (2.1,0)--(6.35,2.55);
 \node[polyInk,rotate=53.47,above] at (3.1,2.835) {$\ell_{\max}\ (m_2)$};
 \node[polyInk,rotate=24.23,below=3pt] at (4.8,1.08) {$\ell_{\min}\ (m_1)$};
 \node[font=\Large] at (4.35,2.6) {$P$};
\end{scope}
\begin{scope}[xshift=7cm]
 \region
 \draw[polyBlue,line width=1pt,->] (1.3,0)--(6.35,5.555);
 \draw[polyOrange,line width=1pt,->] (2.1,0)--(6.35,2.55);
 \node[polyBlue,above left] at (5.4,4.51) {$\ell$};
 \node[polyOrange,above] at (5.9,2.28) {$\ell'$};
 \draw[push,polyBlue,->] (2.3,1.9)--(3.0272727,1.9);
 \draw[push,polyOrange,->] (2.3,1.9)--(5.2666667,1.9);
 \draw[push,polyBlue,->] (3.5,.2)--(3.5,2.42);
 \draw[push,polyOrange,->] (3.5,.2)--(3.5,.84);
 \node[dot] at (2.3,1.9) {};
 \node[above left=3pt] at (2.3,1.9) {$g(\sigma)$};
 \node[dot] at (3.5,.2) {};
 \node[below right=2pt] at (3.5,.2) {$g(\tau)$};
 \foreach \x/\y in {3.0272727/1.9,3.5/2.42}{\draw[polyBlue,line width=.8pt,fill=white] (\x,\y) circle (2.2pt);}
 \foreach \x/\y in {5.2666667/1.9,3.5/.84}{\draw[polyOrange,line width=.8pt,fill=white] (\x,\y) circle (2.2pt);}
 \node[font=\Large] at (4.9,3.2) {$P$};

 \draw[push,polyBlue,->] (4,2.1)--(4,2.97);
 \draw[push,polyOrange,->] (4,2.1)--(5.6,2.1);
 \node[dot] at (4,2.1) {};
 \node[above right=3pt] at (4,2.1) {$g(\eta)$};
 \draw[polyBlue,line width=.8pt,fill=white] (4,2.97) circle (2.2pt);
 \draw[polyOrange,line width=.8pt,fill=white] (5.6,2.1) circle (2.2pt);
\end{scope}

\end{tikzpicture}